\documentclass[times,twocolumn,final]{elsarticle}
\usepackage{cnf}

\usepackage{framed,multirow}
\usepackage{amssymb,amsmath}
\usepackage{latexsym}
\usepackage{booktabs}
\usepackage{url}
\usepackage{xcolor}
\usepackage{hyperref}

\renewcommand{\CheckPageLimit}{}
\makeatletter
\def\ps@headings{%
   \def\@evenhead{{\titleheaderfont\rlap{\thepage}\hfill\@verso\hfill\mbox{}}}%
   \def\@oddhead{{\titleheaderfont\mbox{}\hfill\@verso\hfill\llap{\thepage}}}%
   \let\@oddfoot\relax
   \let\@evenfoot\@oddfoot
}
\makeatother

\makeatletter
\newcommand{\startsupplement}{%
  \setcounter{section}{0}\setcounter{subsection}{0}%
  \setcounter{figure}{0}\setcounter{table}{0}\setcounter{equation}{0}%
  \renewcommand{\thesection}{S\arabic{section}}%
  \renewcommand{\thefigure}{S\arabic{figure}}%
  \renewcommand{\thetable}{S\arabic{table}}%
  \renewcommand{\theequation}{S\arabic{equation}}%
  \renewcommand{\theHsection}{S\arabic{section}}%
  \renewcommand{\theHfigure}{S\arabic{figure}}%
  \renewcommand{\theHtable}{S\arabic{table}}%
  \renewcommand{\theHequation}{S\arabic{equation}}%
  \setlength{\@fptop}{0pt}\setlength{\@fpbot}{0pt plus 1fil}%
  \setlength{\@dblfptop}{0pt}\setlength{\@dblfpbot}{0pt plus 1fil}%
  \setlength{\@fpsep}{10mm plus 2mm}\setlength{\@dblfpsep}{10mm plus 2mm}%
}
\makeatother

\newcommand{\ub}{\bar{u}}
\newcommand{\qt}{\tilde{q}}
\newcommand{\utl}{\tilde{u}}
\newcommand{\dd}{\mathrm{d}}

\journal{Combustion and Flame}

\begin{document}

\verso{Akhil Aravind et al.}

\begin{frontmatter}

\title{Impulse response of a laminar conical flame with fully developed inflow}

\author{Akhil {Aravind}}
\author{Saptarshi {Basu}\corref{cor1}}
\cortext[cor1]{Corresponding author.}
\emailauthor{sbasu@iisc.ac.in}{Saptarshi Basu}
\address{Department of Mechanical Engineering, Indian Institute of Science, Bangalore 560012, India}

\begin{abstract}
The response of a laminar premixed methane-air conical flame ($\phi = 1.12$), stabilised on a long tube with fully developed flow, was measured under single- and dual-frequency acoustic forcing at 20--160 Hz (Strouhal number $\mathrm{St} = 0.66$--5.25), with velocity amplitudes of 6--16\% of the bulk velocity. Heat-release-rate fluctuations were measured with a photomultiplier tube fitted with an OH* filter, and the CH* chemiluminescence field was imaged with a high-speed camera. The velocity fluctuations at the burner rim were obtained with the two-microphone method.
Up to $\mathrm{St} \approx 1.5$, the measured gain and phase agree with a kinematic model based on the fully developed Poiseuille velocity profile, whereas the plug-flow convective model fails at all frequencies.
The Poiseuille kinematics yield an impulse response with two delays, the arrival of the disturbance at the flame tip ($\tau_{c}(0)$) and the transit of flame-front wrinkles from the base to the tip ($\tau_r$), and a short negative lobe at early times arising from the flat flame base.
A delay differential equation (DDE) with this structure and physical constraints, fitted to the single-frequency data up to 45~Hz, predicts the dual-frequency responses within 10\%. The experimental data determine the centroid of the triangular part of its impulse response (9.0~ms), which sets the phase slope, but not the two delays separately. With both delays fixed at their kinematic values, only one parameter remains to be fitted. The resulting model predicts the response at held-out frequencies with errors of 3.1\% at 35~Hz, 6.4\% at 45~Hz, and 15\% at 20~Hz (7.8\% for the single-frequency tones alone).
For $\mathrm{St} \gtrsim 2.8$, the response departs from all the kinematic models tested.

\end{abstract}

\begin{keyword}
\KWD Flame transfer function\sep Laminar premixed flame\sep Poiseuille flow\sep Delay differential equation\sep Dual-frequency forcing\sep System identification
\end{keyword}

\end{frontmatter}

\section*{Novelty and significance statement}
Kinematic models of conical-flame response assume a plug-flow mean velocity, whereas many conical flames are stabilised on long tubes with fully developed Poiseuille flow. We derive the impulse response for this case and show that, unlike the plug-flow model, it captures the measured low-frequency response. It has two delays set by the flame geometry and the flow profile, and a short negative lobe from the flat flame base. A delay differential equation with this structure, its delays taken from the kinematic model and a single coefficient fitted to a few single-frequency measurements, predicts the dual-frequency responses within 10\% and predicts held-out forcing frequencies more accurately than the same model with fitted delays. The data also document the departure of the response from kinematic theory above a Strouhal number of about 2.8.

%% ======================================================================
\section{Introduction}
\label{sec:intro}

The response of a premixed flame to incoming velocity fluctuations is central to predicting thermoacoustic instabilities in practical combustion systems \cite{Schuller2020}. In the linear regime, it is characterised by the flame transfer function (FTF), which is defined as the ratio of the normalised heat-release-rate fluctuations to the normalised velocity fluctuations. The amplitude of the FTF is referred to as the gain, while its phase characterises the phase difference between the heat-release-rate and velocity fluctuations. Its time-domain counterpart is the impulse response function, which, for laminar premixed flames, has been derived analytically and interpreted as a distribution of time delays \cite{Blumenthal2013,Polifke2020}.

For laminar conical flames, kinematic models based on the level-set $G$-equation describe the flame response in terms of the forcing frequency, the mean velocity of the unburnt mixture, the flame speed and the flame geometry \cite{Fleifil1996,Ducruix2000,Schuller2003}. Fleifil et al.~\cite{Fleifil1996} considered uniform and Poiseuille mean flows with in-phase (non-convected) velocity perturbations, Ducruix et al.~\cite{Ducruix2000} generalised the model to arbitrary flame angles in uniform mean flow, and Schuller et al.~\cite{Schuller2003} introduced perturbations convected at the bulk velocity, improving the predicted phase. For a plug flow with disturbances convected at the bulk flow velocity, the impulse response of a conical flame is a triangular function, with two delays \cite{Blumenthal2013,Steinbacher2019}. The first corresponds to the time taken by the velocity disturbance to reach the flame tip, while the second represents the time taken by the flame-front wrinkles to travel from the base to the tip. Since the impulse response consists of line segments, it is equivalent to a three-term delay differential equation (DDE) for the second time derivative of the heat-release-rate fluctuation.

The model predictions deteriorate with increasing frequency \cite{Schuller2002,Kornilov2007,Kornilov2009,Steinbacher2019}, and improved agreement typically requires additional or frequency-dependent parameters, such as a dispersion of convective delays or a frequency-dependent convection speed \cite{Steinbacher2019,Jiang2024,Bayes2024conical}.
Several factors have been identified as possible contributors to this deviation. 
First, the convection velocity of the imposed disturbance differs from the bulk velocity \cite{Birbaud2006,Steinbacher2022,Jiang2024} and varies with the forcing frequency \cite{Jiang2024}. 
Second, the flame base can oscillate rather than remain anchored at the burner rim \cite{Kornilov2007,Karimi2009,Cuquel2013,Giannotta2024}. 
Third, flame stretch modifies the response of short-wavelength wrinkles \cite{Wang2009stretch,Tian2023stretch}.

Apart from the model of Fleifil et al.~\cite{Fleifil1996}, analytical kinematic models of conical flames assume a uniform mean velocity profile, although many laboratory flames are stabilised on long tubes with fully developed flow. A parabolic mean velocity profile changes the steady flame shape, the local flame-front angle and the propagation of disturbances and flame-front wrinkles. 
Tian et al.~\cite{Fuel2024profiles} showed experimentally that the exit profile significantly alters the FTF, with gains exceeding unity at low frequencies for fully developed profiles. 
Non-uniform velocity profiles between plug and Poiseuille flow have been included in $G$-equation models through a calibrated shape parameter \cite{Bayes2024conical}. Delay models have also been identified from measured frequency-response data \cite{Subramanian2015}, but with a generic impulse response whose delays are not derived from the flame geometry or the flow profile.
To the best of our knowledge, the impulse response of a conical flame to velocity disturbances convected along the streamlines of a fully developed Poiseuille flow has not been derived. In this case, the tip-arrival and wrinkle-transit times are no longer linked through the flame angle, and the flat flame base contributes a negative response at early times. Nor has such a physically derived structure been used to constrain a delay model identified from measurements under single- and dual-frequency forcing.

A physically constrained data-driven model could reduce the number of measurements needed to characterise the FTF. Dual-frequency forcing, in turn, tests whether a model identified from single-frequency data predicts the response to simultaneous fluctuations at several frequencies, as encountered in practical combustors \cite{Orchini2016,Jiang2024,Zheng2024}.

This paper (i) measures the FTF of a laminar conical flame stabilised on a long tube under single- and dual-frequency forcing; (ii) derives the impulse response of a conical flame in Poiseuille flow with convected disturbances and shows that, unlike plug-flow kinematics, it captures the low-frequency response; and (iii) uses the structure of this impulse response to identify a constrained DDE and evaluates its predictive capability under single- and dual-frequency forcing.

%% ======================================================================
\section{Experimental Setup}
\label{sec:exp}

\subsection{Burner and Acoustic Forcing}

\begin{figure*}[!t]
\centering
\includegraphics[width=0.8\textwidth]{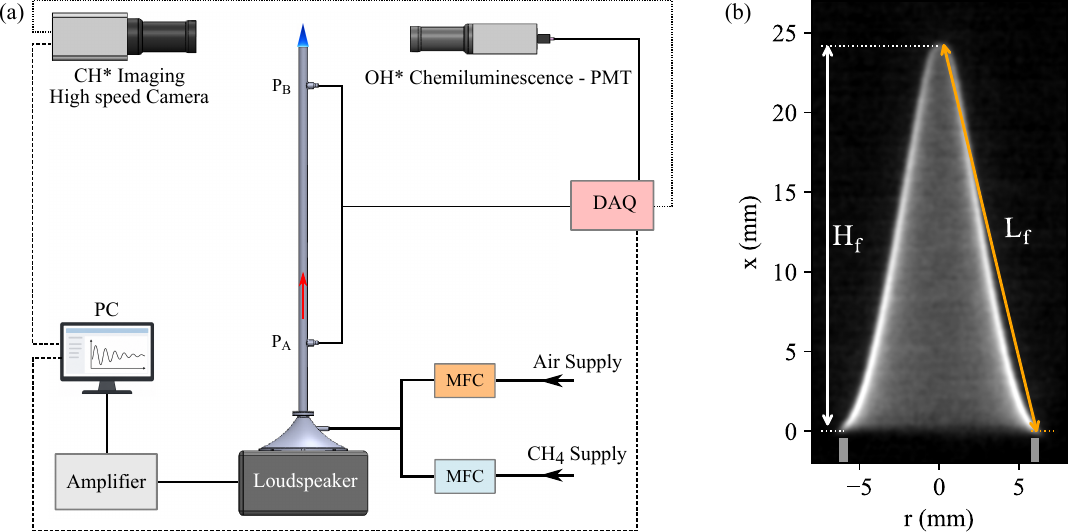}
\caption{\label{fig:setup}(a) Experimental Setup, (b) mean flame image showing the flame height ($H_f$) and the slant length ($L_f$).}
\end{figure*}

A premixed methane-air flame at an equivalence ratio ($\phi$) of 1.12 is stabilized on a vertical tube with an inner radius ($R$) of 6 mm and a length of 0.86 m (Fig. \ref{fig:setup}a). Methane and air are supplied through two precise mass flow controllers (Bronkhorst Flexi-Flow Compact) and mixed in a mixing chamber before entering the tube. The bulk velocity ($\bar{u}$) is 1.15 m/s, and the corresponding Reynolds number ($Re$) is $\sim860$. The tube length exceeds the hydrodynamic entrance length ($\approx 0.6$ m), and therefore the flow is fully developed at the tube exit.

The steady flame has a height ($H_f$) of 23.9 mm and a slant length ($L_f$) of 24.6 mm (Fig. \ref{fig:setup}b). A straight-cone fit gives a cone half-angle ($\alpha$) of $14.1^\circ$.
\textcolor{black}{The flame base is lifted approximately 0.25-0.5 mm above the burner rim.}
It is to be noted that in Fig. \ref{fig:setup}(b), the $x$-axis is aligned in the direction of the bulk flow, with $x=0$ located at the burner exit, while the $r$-axis denotes the radial direction, perpendicular to the bulk flow.

Velocity fluctuations are imposed on the flame using a loudspeaker (BIA-SUB8150V2 8-inch subwoofer), connected to an amplifier (Ahuja SSA 250M) which in turn is connected to a PC (Fig. \ref{fig:setup}a). Sinusoidal signals with prescribed amplitudes and frequencies are generated using a Python script and converted into acoustic forcing by the loudspeaker. Experiments are performed under single- and dual-frequency forcing. Single-frequency (SF) forcing consists of a sinusoidal signal characterised by its amplitude and frequency, whereas dual-frequency (DF) forcing is obtained by superposing two sinusoidal signals, each with its own amplitude and frequency.

The SF experiments cover eight forcing frequencies,
$f \in \{20, 35, 45, 85, 120, 135, 150, 160\}$ Hz,
at three amplitudes, giving a total of 24 cases. The DF experiments combine the first forcing frequency,
$f_1 \in \{20, 85, 120, 160\}$ Hz,
with the second forcing frequency,
$f_2 \in \{35, 45, 135, 150\}$ Hz,
at seven amplitude combinations, giving a total of 112 cases. The velocity amplitudes range from 0.06 to \textcolor{black}{0.16} times the bulk velocity, $\bar{u}$. It should be noted that the forcing frequency is also expressed in terms of the Strouhal number, $\mathrm{St} = {(2\pi f R)}/{\bar{u}}$, in the remainder of this study.

%Throughout this study, the forcing frequency is expressed in terms of the Strouhal number, $\mathrm{St} = {(2\pi f R)}/{\bar{u}}$, and the forcing amplitude, $u_a$, is normalised by the bulk-flow velocity and expressed as $u = u_a/\bar{u}$. 

\subsection{Experimental Diagnostics}

The acoustic velocity at the burner exit is estimated using the two-microphone method \cite{SeybertRoss1977,ChungBlaser1980}. Two pressure transducers (PCB 113b28), denoted $A$ and $B$, are mounted on the burner tube and separated by a distance of $s = 0.60$ m. Transducer B is located $d = 0.09$ m upstream of the burner rim (Fig. \ref{fig:setup}a). 
The pressure signals are acquired simultaneously at a sampling rate of 5 kHz using a data acquisition unit (NI-DAQ, {PCI 6251}).

The global heat-release-rate fluctuations are monitored using OH$^*$ chemiluminescence measured by a Hamamatsu photomultiplier tube (PMT, H11526-110-NF, Fig. \ref{fig:setup}a) fitted with an OH$^*$ bandpass filter (centered at 310 nm, with a bandwidth of 10 nm). The PMT signal is acquired at a sampling rate of 5 kHz using the same data acquisition system.

In addition, the CH$^*$ chemiluminescence field of the flame is recorded using a Phantom high-speed camera ({VEO-E 340L}, Fig. \ref{fig:setup}a) fitted with a CH$^*$ bandpass filter (centered at 435 nm, with a bandwidth of 10 nm). Images are acquired at 500 frames per second, with a spatial resolution of 48.8 $\mu$m/pixel and an exposure time of 2 ms. Once the flame response has reached a statistically stationary state under forcing, the camera and the DAQ are triggered simultaneously.

\section{Data Processing}
\label{sec:processing}

\subsection{Heat-release-rate and flame-area measurements}

The OH$^*$ chemiluminescence signal measured using the PMT is first corrected for background intensity. The resulting signal is used as the heat-release-rate marker, $q$, and the normalised heat-release-rate fluctuation (${q'}/{\bar{q}}$) is calculated as $({q-\bar{q}})/{\bar{q}}$ where $\bar{q}$ is the time-averaged value of the signal. $q$ is used as the primary heat-release-rate marker throughout the remainder of this study.

The high-speed images are processed to reconstruct the flame geometry and estimate its surface area. The images are first corrected for background intensity by subtracting the median intensity of a flame-free region from each pixel row. They are then smoothed using a Gaussian filter with a standard deviation of 2.5 pixels (0.12 mm). At each axial location $x$, the right and left flame boundaries are identified as the ridges (local intensity maxima) of the line-of-sight-integrated chemiluminescence. The ridge locations are determined by fitting a second-order polynomial through the peak intensity and its two neighbouring pixels and locating the maximum of the fitted polynomial, thereby allowing the boundaries to be extracted at sub-pixel resolution.

\begin{figure}[!t]
\centering
\includegraphics[width=0.9\columnwidth]{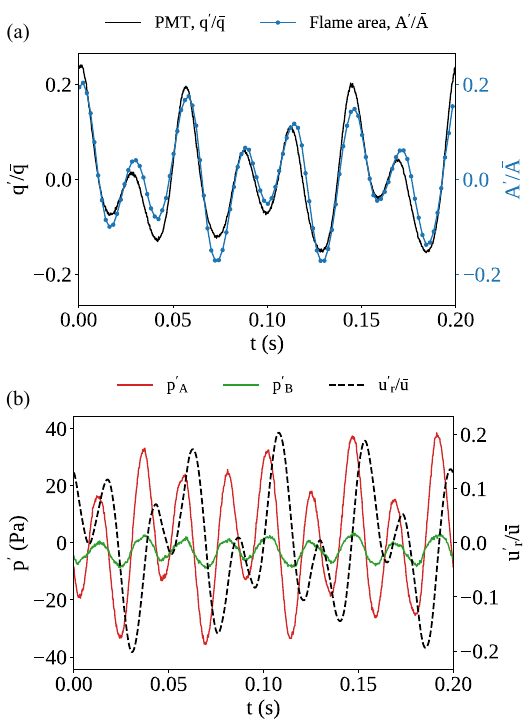}
\caption{\label{fig:sample_signals}(a) PMT signal compared against flame area variation in the normalised sense. (b) Reconstructed velocity signal alongside the readings from pressure transducers $A$ and $B$.}
\end{figure}

Assuming an axisymmetric flame, the local flame radius is calculated as
\begin{equation}
    r(x) = \frac{y_r(x)-y_l(x)}{2},
\end{equation}
where $y_r$ and $y_l$ denote the right and left flame boundaries, respectively. The resulting radius distribution is smoothed along the axial direction using a second-order Savitzky--Golay filter with a window of 21 pixels (approximately 1 mm), which also provides the local slope $\mathrm{d}r/\mathrm{d}x$. The surface area of the resolved portion of the flame is then calculated as
\begin{equation}
    A_\mathrm{body} = \int_{x_b}^{x_0} 2\pi r(x)
    \sqrt{1+\left(\frac{\mathrm{d}r}{\mathrm{d}x}\right)^2}\,\mathrm{d}x,
\end{equation}
where $x_b$ is the axial location of the flame base and $x_0$ is the location closest to the tip at which both boundaries can still be resolved. Near the tip, the two boundaries converge to within the width of the smoothing kernel and can no longer be distinguished. An axial location is therefore considered resolved only if the ridge intensity on both sides exceeds 35\% of the ridge intensity near the flame base and is at least four times the background noise level.

The flame tip, $x_t$, is identified from the intensity distribution along the flame axis. Starting from $x_0$, it is defined as the farthest axial location up to which the luminous region remains continuous, with the centreline intensity remaining above 15\% of the ridge intensity near the flame base. The unresolved region between $x_0$ and $x_t$ is approximated by a right circular cone with a base radius of $r_0 = r(x_0)$ and a height of $h = |x_0-x_t|$. Its lateral surface area, $A_\mathrm{tip} = (\pi r_0 \sqrt{r_0^2+h^2})$ is added to the resolved flame area to obtain the total flame surface area, $A = A_\mathrm{body} + A_\mathrm{tip}$. 
It is worth noting that the spatial filtering lengths are considerably smaller than the characteristic flame-wrinkle wavelengths (7-14 mm at 160 Hz, with larger wavelengths at all lower frequencies), suggesting that their influence on the reconstructed flame geometry is minimal. A comparison between the normalized OH$^*$ chemiluminescence signal and the reconstructed flame-area time series is presented in Fig. \ref{fig:sample_signals}(a). The two signals exhibit similar variations, with comparable temporal trends.

\subsection{Acoustic velocity reconstruction}

The acoustic velocity at the burner exit is reconstructed from the pressure measurements using the two-microphone method. The highest forcing frequency considered in this study (160 Hz) is considerably lower than the cut-off frequency of the lowest non-planar acoustic mode (approximately 17 kHz) for the present tube geometry \cite{Munjal2014,Rienstra2004}. Therefore, only the plane acoustic mode can propagate over the experimental frequency range. Additionally, the mean-flow Mach number is negligible ($\bar{u}/c \approx 0.003$), allowing mean-flow effects on acoustic wave propagation to be neglected. Visco-thermal losses over the distance between the transducers and the burner exit are also assumed to be negligible.

Under these assumptions, the acoustic pressure and velocity can be represented as a superposition of waves travelling towards and away from the burner exit. Using the harmonic convention $e^{i\omega t}$, the pressure phasor is expressed as
\begin{equation}
    \hat{p}(x) = P^+ e^{-ikx} + P^- e^{ikx},
    \label{eq:pwaves}
\end{equation}
where $P^+$ and $P^-$ are the complex amplitudes of the waves traveling towards and away from the burner exit, respectively, and $k = \omega/c$ is the wavenumber. The corresponding acoustic velocity phasor is
\begin{equation}
    \hat{u}(x) =
    \frac{P^+ e^{-ikx}-P^- e^{ikx}}{\rho c},
    \label{eq:uwaves}
\end{equation}
where $\rho$ and $c$ are the density and speed of sound of the unburnt mixture, and $\omega$ is the angular frequency ($=2 \pi f$).
Writing Eq. (\ref{eq:pwaves}) at the two transducer locations, $x_A$ and $x_B$, and solving for the travelling-wave amplitudes gives
\begin{equation}
    P^+ =
    \frac{\hat{p}_A e^{ikx_B}-\hat{p}_B e^{ikx_A}}
    {2i\sin(ks)},
    \qquad
    P^- =
    \frac{\hat{p}_B e^{-ikx_A}-\hat{p}_A e^{-ikx_B}}
    {2i\sin(ks)}
\end{equation}

where $s=x_B-x_A$ is the distance between the transducers $A$ and $B$; and $\hat{p}_A$ and $\hat{p}_B$ are the corresponding pressure phasors. Since the burner exit is located at $x=0$, the acoustic velocity phasor at the burner exit is obtained as
\begin{equation}
    \hat{u}_r =
    \frac{P^+-P^-}{\rho c}
    =
    \frac{\hat{p}_A\cos(kx_B)-\hat{p}_B\cos(kx_A)}
    {i\rho c\sin(ks)}.
    \label{eq:twomic}
\end{equation}

Figure \ref{fig:sample_signals}(b) shows a reconstructed velocity time series alongside the corresponding pressure signals recorded by transducers $A$ and $B$. 

\subsection{Signal processing and phasor estimation}
The PMT and pressure-transducer signals are processed using a common harmonic fitting procedure. Following background correction and subtraction of the mean value, each signal is fitted at the imposed forcing frequencies. For a signal $I(t)$, its harmonic component at a frequency $f$ is represented as
\begin{equation}
    I(t) \approx \mathrm{Re}\left(\hat{I}e^{i\omega t}\right),
    \qquad \hat{I} = a - ib,
    \label{eq:phasor}
\end{equation}
where $\hat{I}$ is the corresponding complex phasor. For a zero-mean signal $I(t_n)$ sampled at times $t_n$, the coefficients $a$ and $b$ are obtained using a least-squares fit by minimising $\sum_n \left[I(t_n)-a\cos(\omega t_n)-b\sin(\omega t_n)\right]^2$.
For dual-frequency cases, the signal is fitted as a linear superposition of the two imposed frequency components.

The modulus of the phasor represents the oscillation amplitude, while its argument gives the phase. The pressure phasors obtained from the two transducers are used in Eq. (\ref{eq:twomic}) to reconstruct the acoustic velocity phasor at the burner exit.

\subsection{FTF Estimation from Measured Data}
\label{sec:ftfest}
\begin{figure}[!t]
\centering
\includegraphics[width=0.9\columnwidth]{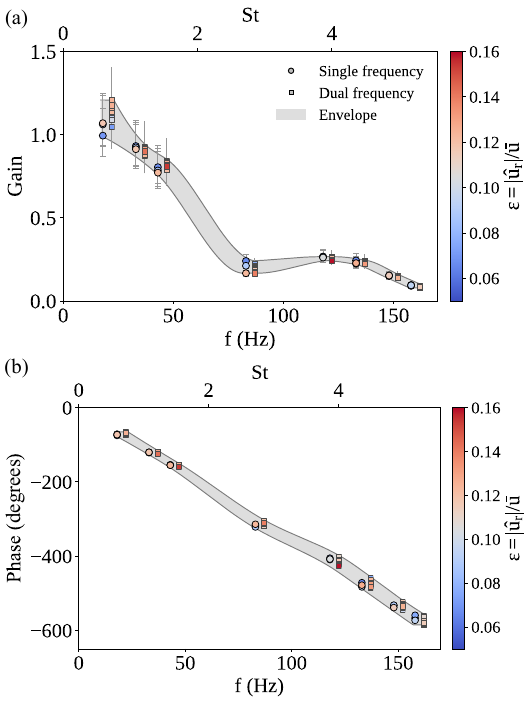}
\caption{\label{fig:Measured_Gain_Phase} (a) Measured gain and (b) phase of all SF (circles) and DF (squares) tones. Error bars correspond to 95\% confidence interval from the transducer sensitivity (common to all tones). The grey band in the figure encloses the measured scatter. SF and DF symbols are offset by $\pm2$ Hz for clarity.}
\end{figure}

The flame transfer function (FTF) is obtained from the ratio of the normalised heat-release-rate and acoustic velocity phasors at each forcing frequency. It is defined as
\begin{equation}
    F(f) =
    \frac{\hat{q}/\bar{q}}{\hat{u}_r/\bar{u}},
    \label{eq:ftf}
\end{equation}
where $\hat{q}$ is the heat-release-rate phasor obtained from the PMT signal, $\hat{u}_r$ is the acoustic velocity phasor at the burner exit (Eq. \ref{eq:twomic}), and $\bar{q}$ and $\bar{u}$ are the mean heat-release-rate marker and bulk-flow velocity, respectively. The FTF gain and phase are given by
\begin{equation}
    \mathrm{Gain}=|F(f)|,
    \qquad
    \mathrm{Phase}=\arg[F(f)].
\end{equation}
For dual-frequency forcing, Eq. (\ref{eq:ftf}) is applied separately at each imposed frequency, using the heat-release-rate and velocity phasors at that frequency obtained from the simultaneous fit.
The uncertainty of the velocity measurement is propagated by Monte Carlo sampling of the pressure-transducer sensitivity
($\pm 15$ \%). The resulting 95 \% confidence interval of the gain is $-12 \%$ to $17 \%$ (Supplementary Section~\ref{sec:s_ftf}). It is the same for every tone and leaves the phase unaffected, because it scales the velocity of all runs by the same factor. It therefore moves all gains up or down together but does not affect the variation of the gain with frequency, the comparison between SF and DF forcing, or the phase.
The spread in gain across the three SF runs, recorded at different forcing amplitudes, is about 1--4\% of the mean at most frequencies. At 85~Hz, the spread is larger (18\%), with a slight decrease in gain with increasing forcing amplitude. However, this variation is of the order of the experimental uncertainties (Supplementary Section~\ref{sec:s_amplitude}).
The corresponding standard deviation in phase ranges from 0.7$^\circ$ to 6.9$^\circ$.
The gain and phase estimated from the single- and dual-frequency forcing experiments are presented in Fig. \ref{fig:Measured_Gain_Phase}. The grey band in the figure encloses the measured scatter. The comparison between the FTFs obtained from the flame surface area and the measured PMT signal is presented in Supplementary Section~\ref{sec:s_area}.

%% ======================================================================

\section{Linearity of the response}
\label{sec:linearity}
To characterise the flame response to both single- and dual-frequency forcing using a single flame transfer function, it is necessary to establish that the response at a given forcing frequency depends neither on the forcing amplitude nor on the presence of a second tone (linear flame response).

\textit{Harmonic content:} In every SF run, the heat-release signal contains a second harmonic, with $|\hat q(2f)|/|\hat q(f)| = 3.6$--9.7\%, generated predominantly by the flame, as the velocity signal contains less than 0.6\% at $2f$. This ratio increases approximately linearly with the normalised velocity amplitude, $\varepsilon = |\hat u_r|/\bar u$, which is consistent with a weak quadratic nonlinearity (Supplementary Section~\ref{sec:s_harmonics}). For a system with a weak quadratic nonlinearity, the first nonlinear correction to the first-harmonic amplitude enters at order $\varepsilon^3$. Consequently, the gain, $|\hat q(f)|/\varepsilon$, deviates from its linear value only at order $\varepsilon^2$. Thus, the presence of higher harmonics does not, by itself, invalidate a linear FTF. Its applicability is examined directly below by comparing the gain and phase at each forcing frequency under single- and dual-frequency forcing.

\textit{Amplitude dependence and presence of a second tone:} At each frequency, the gain and phase obtained from all 31 tones (3 SF and 28 DF, with $\varepsilon = 0.06$--0.16) are plotted in Fig. \ref{fig:Measured_Gain_Phase}. Considering the SF runs, the gain and phase exhibit relatively weak dependence on forcing amplitude across most frequencies. A somewhat more noticeable gain variation is observed at 85 Hz, although it remains within the range of experimental uncertainty (Supplementary Section~\ref{sec:s_amplitude}). Overall, the results indicate that variations in forcing amplitude have a limited influence on the measured flame response over the investigated range. Additionally, at each forcing frequency, the DF response remains comparable to the corresponding SF response at the same frequency and amplitude, with a gain ratio of 0.85--1.17 (with a mean absolute deviation of 4.6\% from unity) and a phase difference of at most $22^\circ$ (with a mean absolute difference of 4.7$^\circ$). 
\textcolor{black}{The largest systematic difference occurs at 20~Hz, where all 28 DF tones have a higher gain than the SF mean, and the mean DF gain (1.147) exceeds the SF gain (1.041) by 10\%, while the phases differ by only 3.5$^\circ$.}
At the other frequencies, the mean DF/SF gain ratio lies between 0.92 and 1.04. 
The flame-area gain shows no such offset (Supplementary Section~\ref{sec:s_area}), so the offset arises in the chemiluminescence signal alone. Further details are provided in Supplementary Section~\ref{sec:s_amplitude}.

In summary, the flame exhibits weak nonlinearity, but its first-harmonic response remains approximately linear within the experimental uncertainty under both single- and dual-frequency forcing.

%% ======================================================================
\section{Kinematic model with fully developed inflow}
\label{sec:model}

This section derives the linear response of a conical flame anchored on a tube to velocity disturbances when the exit flow is fully developed  (Fig. \ref{fig:geometry}a). 
The derivation follows the conventional kinematic approach \cite{Fleifil1996,Ducruix2000,Schuller2003}, combining the Poiseuille mean flow of Fleifil et al. \cite{Fleifil1996} with the convected disturbance of Schuller et al. \cite{Schuller2003}, and keeps the radial variation of the mean velocity throughout. 
%Its result is an impulse response $h(T)$, and the flame transfer function is its Fourier transform.

\subsection{Assumptions and description of the flame front}
\label{sec:front}

The flame is treated as an infinitely thin front that separates fresh gas from burnt gas and propagates normal to itself into the fresh gas at the laminar burning velocity ($S_L$). The problem is axisymmetric, and the following simplifying assumptions are made:
\begin{enumerate}
\item The fresh gas is assumed to move only in the axial direction, with a velocity given by $u(r,t) = u_0(r) + u'(r,t)$, where $u_0(r)$ and $u'(r,t)$ denote the mean and fluctuating axial velocity components, respectively. The radial components of the flow are neglected.
\item The flow ahead of the flame is not modified by the flame itself (gas expansion effects at the flame front on the upstream flow are neglected).
\item The flame speed ($S_L$) is considered a constant, neglecting the effects of flame stretch and curvature on the burning velocity.
\item The flame base is anchored at the exit plane, $x = 0$.
\item The heat-release rate is proportional to the flame surface area, $\dot Q = \rho_u S_L \Delta h\, A$, such that $\dot Q'/\bar{\dot Q} = A'/\bar A$, where $\rho_u$ is the fresh-gas density and $\Delta h$ is the enthalpy of reaction per unit mass.
\item The fluctuation amplitudes are assumed to be small.
\end{enumerate}

Since the flame is a single-valued surface over the radius, its position can be written as a height $x = \xi(r,t)$ above the exit plane. 
In terms of the level-set function $G(x,r,t) = x - \xi(r,t)$, the flame front is defined by the surface $G = 0$. The fresh-gas region corresponds to $G < 0$, while the burnt-gas region corresponds to $G > 0$ (Fig. \ref{fig:geometry}a).
A surface that moves with the flow and, in addition, propagates at speed $S_L$ normal to itself towards negative $G$ satisfies the kinematic equation
\begin{equation}
\frac{\partial G}{\partial t} + \mathbf{u}\cdot\nabla G = S_L\,|\nabla G|.
\label{eq:levelset}
\end{equation}
With $\mathbf{u} = u\,\mathbf{e}_x$, $\partial G/\partial t = -\partial\xi/\partial t$, $\partial G/\partial x = 1$ and $|\nabla G| = \sqrt{1 + (\partial\xi/\partial r)^2}$, Eq. (\ref{eq:levelset}) can be simplified as
\begin{equation}
\frac{\partial \xi}{\partial t} = u(r,t) - S_L\sqrt{1 + \left(\frac{\partial \xi}{\partial r}\right)^2}.
\label{eq:geq}
\end{equation}
The above equation implies that the flame front moves upward when the local axial velocity exceeds its normal propagation speed projected on the axis, and downward otherwise.

\subsection{Steady flame in Poiseuille flow}
\label{sec:steady}

\begin{figure}[!t]
\centering
\includegraphics[width=0.9\columnwidth]{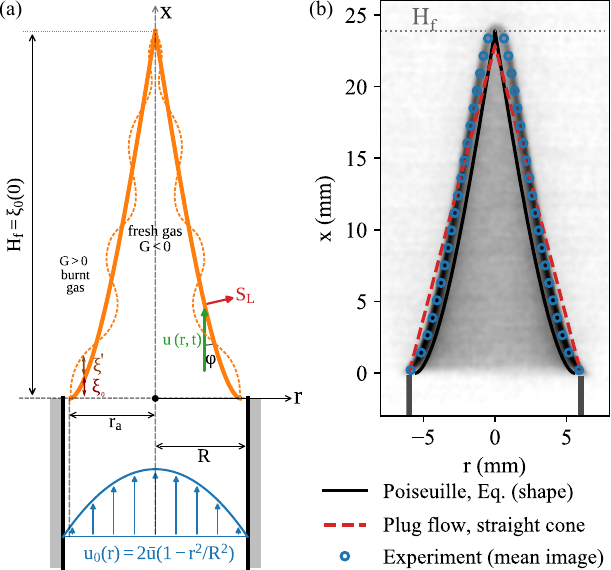}
\caption{\label{fig:geometry} (a) Schematic illustrating the setup for the theoretical model. (b) Shape $\xi_0(r)$ from Eq.~(\ref{eq:shape}) compared with a straight cone at the measured half-angle, alongside the experimental image.}
\end{figure}

The exit flow of the long tube is fully developed, and the velocity profile can be expressed as,
\begin{equation}
u_0(r) = 2\ub\left(1 - \frac{r^2}{R^2}\right),
\label{eq:poiseuille}
\end{equation}
%with bulk velocity $\ub$ and tube radius $R$: twice the bulk velocity on the axis and zero at the wall. 
For the steady flame, $\partial\xi_0/\partial t = 0$ in Eq. (\ref{eq:geq}), and therefore, $u_0 = S_L\sqrt{1 + (\mathrm{d}\xi_0/\mathrm{d}r)^2}$. It is to be noted that the subscript $'0'$ is used to indicate the unforced condition (steady flame). This implies that the local flow velocity normal to the front equals $S_L$. Introducing the local half-angle $\varphi(r)$ between the local front and the burner axis, $\tan\varphi = -(\mathrm{d}\xi_0/\mathrm{d}r)^{-1}$, this gives
\begin{equation}
\frac{\mathrm{d}\xi_0}{\mathrm{d}r} = -\frac{\sqrt{u_0^2 - S_L^2}}{S_L},
\qquad
\sin\varphi = \frac{S_L}{u_0},
\label{eq:steady}
\end{equation}
A steady front can exist only where $u_0 \geq S_L$. Therefore, the outer edge of the flame base lies at the radius ($r_a$) where $u_0 = S_L$,
\begin{equation}
r_a = R\sqrt{1 - \frac{S_L}{2\ub}},
\label{eq:ra}
\end{equation}
where the front is horizontal ($\varphi = 90^\circ$). Towards the burner axis, the flow is faster and the front is steeper. On the axis $\sin\varphi = S_L/(2\ub)$. Integrating Eq. (\ref{eq:steady}) inward from the base, where $\xi_0(r_a) = 0$, gives the flame shape
\begin{equation}
\xi_0(r) = \int_r^{r_a}\frac{\sqrt{u_0(r')^2 - S_L^2}}{S_L}\,\mathrm{d}r',
\label{eq:shape}
\end{equation}
and the flame height $H = \xi_0(0)$. 
In the above equation, the only unknown parameter is $S_L$, which is determined by matching the model flame height to the measured value, $\xi_0(0) = H_f = 23.9$ mm (Fig. \ref{fig:geometry}b). This gives $S_L = 0.369$ m/s, a base radius of $r_a = 5.50$~mm (Eq.~\ref{eq:ra}) and a tip angle of $9.2^\circ$. Without any further adjustment, the model predicts a slant length of 24.7 mm, compared with the measured value of 24.6 mm.
For comparison, a straight conical flame in plug flow with the measured half-angle $\alpha = 14.1^\circ$ would require $S_L = \bar{u}\sin\alpha = 0.28$ m/s. It is worth noting that the value of $S_L$ estimated using the Poiseuille flow model is closer to the expected laminar burning velocity at an equivalence ratio of 1.12. 
A comparison of the predicted flame shapes for the Poiseuille and plug-flow velocity profiles with the experimental flame image is presented in Fig. \ref{fig:geometry}(b).

\subsection{Velocity disturbance reaching the front}
\label{sec:disturbance}

\begin{figure}[!t]
\centering
\includegraphics[width=0.9\columnwidth]{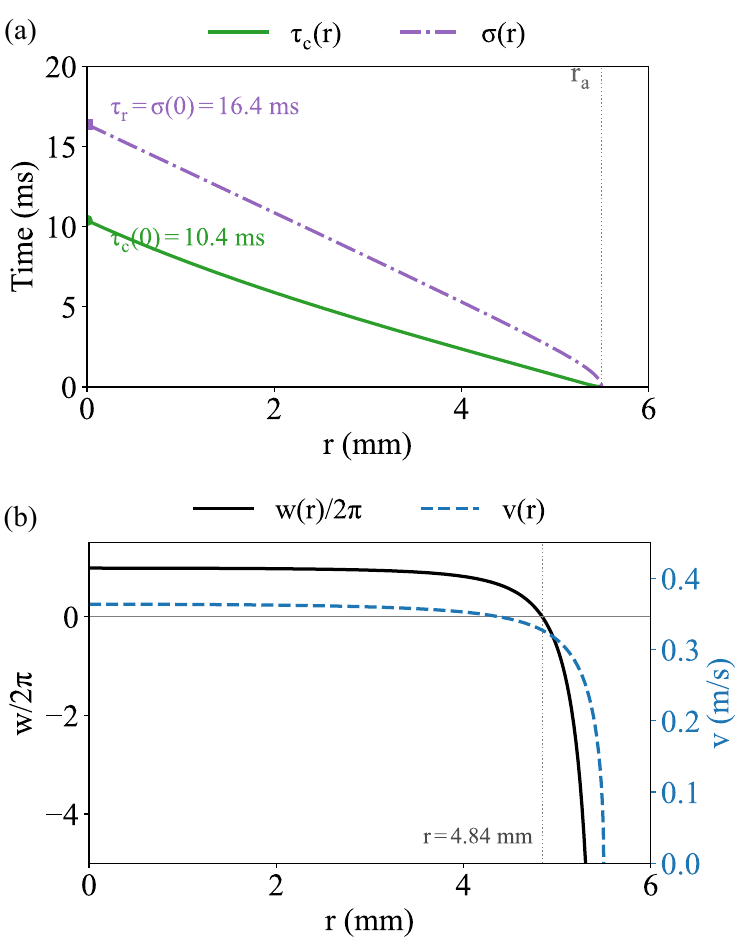}
\caption{\label{fig:theo_model_scales} (a) Convective arrival time $\tau_c(r)$ (Eq.~\ref{eq:tauc}) and wrinkle age $\sigma(r)$ (Eq.~\ref{eq:sigma}); (b) Area weight $w(r)/2\pi$ (Eq.~\ref{eq:area}) and wrinkle propagation speed $v(r)$ (Eq.~\ref{eq:lin}).}
\end{figure}

Acoustic forcing produces a fluctuation of the velocity at the burner rim (exit plane), $u_r'(t)$, which is the quantity measured with the two-microphone method. Its radial distribution at the exit is described by a profile shape $W(r)$, normalised to a bulk average of one,
\begin{equation}
\frac{2}{R^2}\int_0^R W(r)\,r\,\mathrm{d}r = 1,
\label{eq:Wnorm}
\end{equation}
so that the axial velocity fluctuation at the exit is $u'(r,x=0,t) = W(r)\,u_r'(t)$. The profiles considered are discussed in Sec. \ref{sec:profiles}. 
Following the convective model of Schuller et al. \cite{Schuller2003}, the disturbance is assumed to be carried downstream along each streamline at the local mean velocity $u_0(r)$. It therefore reaches the front, at height $\xi_0(r)$, after the convective time.
\begin{equation}
\tau_c(r) = \frac{\xi_0(r)}{u_0(r)},
\label{eq:tauc}
\end{equation}
and the velocity fluctuation acting on the front is
\begin{equation}
u'(r,\xi_0,t) = W(r)\,u_r'\big(t - \tau_c(r)\big).
\label{eq:udist}
\end{equation}
The convective time is zero at the base (since $\xi_0 = 0$) and largest on the axis, where the disturbance must travel the flame height at the centreline velocity. For the Poiseuille exit velocity profile, $\tau_c(0) = H_f/(2\bar{u}) = 10.4$ ms (Fig. \ref{fig:theo_model_scales}a). This represents the first characteristic timescale of the model, referred to as the \emph{tip arrival time}.

\subsection{Linearised flame front dynamics}
\label{sec:linear}
The response of the flame front at a given instant can be expressed as its steady shape plus a small perturbation, $\xi = \xi_0 + \xi'$ (Fig. \ref{fig:geometry}a). Substituting for $\xi$ in Eq. (\ref{eq:geq}) and expanding the terms to first order, and subtracting the steady equation (Eq. \ref{eq:steady}) gives
\begin{equation}
\frac{\partial\xi'}{\partial t} - v(r)\,\frac{\partial\xi'}{\partial r} = u'(r,\xi_0,t),
\qquad
v(r) = \frac{S_L\sqrt{u_0^2 - S_L^2}}{u_0}.
\label{eq:lin}
\end{equation}
Equation (\ref{eq:lin}) describes the transport of flame-front fluctuations. A fluctuation/wrinkle of the flame front is created by the local velocity fluctuation, and is transported radially inward, from the base towards the tip, at the speed $v(r)$. This speed is close to $S_L$ over most of the flame but decreases to zero at the base, where the flame front is flat (Fig. \ref{fig:theo_model_scales}b). Because the base is anchored, no wrinkle enters at the base, which implies $\xi'(r_a,t) = 0$.

It is convenient to label each radius by the time a wrinkle needs to travel to it from the base, the \emph{wrinkle age}
\begin{equation}
\sigma(r) = \int_r^{r_a}\frac{\mathrm{d}r'}{v(r')}.
\label{eq:sigma}
\end{equation}
The age increases from $\sigma = 0$ at the base to the \emph{wrinkle transit time at the tip}, $\tau_r = \sigma(0) = 16.4$ ms. This is the second characteristic timescale of the model (Fig. \ref{fig:theo_model_scales}a). 
With $\mathrm{d}\sigma/\mathrm{d}r = -1/v$, Eq. (\ref{eq:lin}) becomes 
\begin{equation}
\frac{d\xi'}{dt} =  \frac{\partial\xi'}{\partial t} + \frac{\partial\xi'}{\partial\sigma} = u'(r,\xi_0,t)
\label{eq:Final_De}
\end{equation}
The solution to the above equation with the condition $\xi'(\sigma = 0, t) = 0$ is found by integrating along the path of a wrinkle. A wrinkle observed at age $\sigma$ at time $t$ had the age $\sigma_1 < \sigma$ at the earlier time $t - (\sigma - \sigma_1)$, and collected the local velocity fluctuation all along its path. Integrating Eq. (\ref{eq:Final_De}) alongside the formulation for $u'$ in Eq. (\ref{eq:udist}), we get,
\begin{equation}
\xi'(\sigma,t) = \int_0^{\sigma} W(\sigma_1)\;u_r'\big(t - \tau_c(\sigma_1) - (\sigma - \sigma_1)\big)\,\mathrm{d}\sigma_1,
\label{eq:wrinkle}
\end{equation}
where $W$ and $\tau_c$ are now written as functions of the wrinkle age. Each contribution is delayed by the time ($\tau_c(\sigma_1)$) the disturbance needed to reach the front at the radius of age $\sigma_1$, plus the time ($\sigma - \sigma_1$) the wrinkle it created needed to travel from there to the radius of age $\sigma$.

\subsection{Flame-area response}
\label{sec:area}
The surface area of the axisymmetric front is
\begin{equation}
A = \int_0^{r_a} 2\pi r\sqrt{1 + \left(\frac{\partial\xi}{\partial r}\right)^2}\,\mathrm{d}r .
\label{eq:Afull}
\end{equation}
For a steady flame, the surface area of the flame front reduces to
\begin{equation}
A_0 = \bar A = \frac{1}{S_L}\int_0^{r_a} 2\pi r\,u_0(r)\,\mathrm{d}r,
\label{eq:Abar}
\end{equation}
The above equation implies that $\bar A$ can be interpreted as the ratio of the volumetric flow rate through the flame to the laminar burning velocity. Linearising Eq. (\ref{eq:Afull}) as in Sec. \ref{sec:linear} gives $A' = -\int_0^{r_a} 2\pi r\cos\varphi\,(\partial\xi'/\partial r)\,\mathrm{d}r$. Integrating by parts, the boundary terms vanish, and $A'$ reduces to
\begin{equation}
A' = \int_0^{r_a} w(r)\,\xi'(r,t)\,\mathrm{d}r,
\qquad
w(r) = 2\pi\,\frac{\mathrm{d}(r\cos\varphi)}{\mathrm{d}r}
\label{eq:area}
\end{equation}
The area weight $w(r)$ describes how a local displacement of the flame front affects its total surface area. Where the front is steep and nearly straight, $\cos\varphi \approx 1$ and varies slowly, and $w \approx 2\pi$. Near the flat foot, $\cos\varphi$ decreases sharply towards zero, causing $w$ to become strongly negative (Fig. \ref{fig:theo_model_scales}b; $w < 0$ for $r > 4.84$ mm). 
%This means that raising the nearly horizontal foot makes the flame front steeper and reduces its local surface area. Since $\cos\varphi(r_a) = 0$, the weight integrates to zero, $\int_0^{r_a} w\,\mathrm{d}r = 2\pi\,[r\cos\varphi]_0^{r_a} = 0$. Consequently, a uniform displacement of the entire flame front does not change its surface area.

\subsection{Impulse response and transfer function}
\label{sec:kernel}
Substituting Eq. (\ref{eq:wrinkle}) into Eq. (\ref{eq:area}) yields an expression for $A'$. Normalising this expression by the steady flame area gives $\qt = A'/\bar{A}$. Changing the integration variable in Eq. (\ref{eq:area}) from $r$ to $\sigma$, using $\mathrm{d}r = -v\,\mathrm{d}\sigma$, the flame response can be expressed in the form of a convolution.
\begin{equation}
\qt(t) = \int_0^{\infty} h(T)\,\utl(t - T)\,\mathrm{d}T
\label{eq:conv}
\end{equation}
where, $\tilde u = u_r'/\bar u$ and the impulse function ($h(T)$) is defined as,
\begin{equation}
h(T) = \frac{\ub}{\bar A} \left[ \int_{0}^{\tau_r} \Omega(\sigma) \left( \int_{0}^{\sigma} W(\sigma_1) \delta\big(T - D(\sigma,\sigma_1)\big) d\sigma_1 \right) d\sigma \right]
\label{eq:kernel}
\end{equation}
Here, $D = \tau_c(\sigma_1) + \sigma - \sigma_1$, $\Omega = wv$, $h(T)$ is the area response to a short velocity pulse of unit integral, and $\delta$ is the Dirac delta function. Equation (\ref{eq:kernel}) shows that the impulse response is a weighted distribution of total delays $D$. A pulse that reaches the flame front at the radius corresponding to age $\sigma_1$ (after a time $\tau_c(\sigma_1)$) generates a wrinkle. This wrinkle modifies the flame area as it propagates through radii of larger age $\sigma$, taking a further time $\sigma-\sigma_1$. Its contribution is weighted by the local disturbance amplitude $W$, the area weight $w$, and the wrinkle propagation speed $v$.
The shortest delays correspond to disturbances that reach the flame front near its base, while the longest correspond to wrinkles that propagate towards the tip. Contributions from the flat foot ($w < 0$) arrive first, producing a short negative lobe at small $T$. The bulk of the response arrives around the tip arrival time $\tau_c(0)$, and the response terminates when the last wrinkles reach the tip, at $\tau_r$ (Fig. \ref{fig:kernels}b).

The flame transfer function is the Fourier transform of the impulse response,
\begin{equation}
F(\omega) = \int_0^{\infty} h(T)\,e^{-i\omega T}\,\mathrm{d}T.
\label{eq:Fmodel}
\end{equation}
Its value at zero frequency, the steady-state gain $F(0) = \int_0^\infty h(T)\,\mathrm{d}T$, represents the fractional change in flame area produced by a slow change in the flow rate. When the disturbance has the same profile as the mean flow ($W = u_0/\bar{u}$), a slow change in the flow rate simply rescales the mean velocity, and the flame area changes in the same proportion. Consequently, $F(0) = 1$. When the velocity profile shape depends on frequency (Sec. \ref{sec:profiles}), the impulse response $h(T)$ is obtained by evaluating Eq. (\ref{eq:Fmodel}) at each frequency and then transforming back to the time domain.

\textit{Numerical evaluation.} 
The steady flame shape, $\tau_c$, $\sigma$, and $w$ are computed on a radial grid that is refined towards the base, where these quantities vary rapidly. The coordinate $\sigma$ is integrated using the midpoint rule to handle the integrable singularity of $1/v$ at $r_a$. The transfer function is evaluated by numerical integration of Eq. (\ref{eq:Fmodel}) at each frequency. The impulse response is then obtained by applying the inverse discrete Fourier transform, evaluated over the frequency range 0-2500 Hz in 1 Hz increments, with $F(0)$ set to 1. 
%Before the inverse transform, the frequency response is multiplied by a Gaussian taper, $\exp[-(f/1500 \mathrm{Hz})^2]$, to suppress ringing caused by frequency truncation. 
The area under the resulting $h(T)$ agrees with $F(0)$ to within 2\%.

\subsection{Disturbance profiles}
\label{sec:profiles}
The profile shape $W(r)$ of the velocity disturbance at the exit, Eq. (\ref{eq:udist}), depends on how the oscillating flow develops in the tube. For a long tube, the pressure-gradient term in the axial momentum equation for laminar pipe flow driven by a harmonic pressure gradient can be expressed as $-\partial p'/\partial x = \mathrm{Re}[\hat G e^{i\omega t}]$. This simplifies the axial momentum equation to
\begin{equation}
i\omega\,\hat u(r) = \frac{\hat G}{\rho} + \nu\left(\frac{\mathrm{d}^2\hat u}{\mathrm{d}r^2} + \frac{1}{r}\frac{\mathrm{d}\hat u}{\mathrm{d}r}\right),
\qquad \hat u(R) = 0,
\label{eq:womom}
\end{equation}
where $\nu$ is the kinematic viscosity. Its solution, normalised to a bulk average of one as in Eq. (\ref{eq:Wnorm}), is the Womersley profile \cite{Womersley1955}
\begin{equation}
W(r;\omega) = \frac{1 - J_0(\kappa r)/J_0(\kappa R)}{1 - 2J_1(\kappa R)/[\kappa R\,J_0(\kappa R)]}
\label{eq:womersley}
\end{equation}
where $\kappa R = i^{3/2}\,\mathrm{Wo}$, $\mathrm{Wo} = R\sqrt{\omega/\nu}$, $\kappa$ is the complex viscous wavenumber ($\kappa = i^{3/2} \sqrt{\omega/\nu}$) and $J_0$ and $J_1$ are Bessel functions of the first kind. The Womersley number ($\mathrm{Wo}$) compares the tube radius with the thickness of the oscillating viscous (Stokes) layer at the wall, $\delta_s = \sqrt{2\nu/\omega} = \sqrt{2}\,R/\mathrm{Wo}$. In the limit $\mathrm{Wo} \to 0$ (slow oscillations), the velocity profile approaches the parabolic profile of the steady Poiseuille flow, $W = u_0/\bar{u}$. At large $\mathrm{Wo}$, the profile develops a nearly uniform core and a thin viscous layer near the wall, with a slight velocity overshoot adjacent to this layer. For the present tube, $\mathrm{Wo}$ ranges from 17 to 48 over the forcing frequency range of 20--160 Hz. Thus, the disturbance profile is nearly uniform over most of the cross-section and differs substantially from the parabolic mean-flow profile.
Three velocity profiles are compared (Fig. \ref{fig:kernels}a).
\begin{enumerate}
    \item The \emph{Womersley} profile, given by Eq. (\ref{eq:womersley}), represents the expected disturbance profile for the present Womersley numbers. It depends on frequency and approaches the parabolic profile as $\omega \to 0$, giving $F(0) = 1$.

    \item The quasi-steady \emph{parabolic} profile, $W = u_0/\bar{u} = 2(1-r^2/R^2)$, concentrates the disturbance in the faster-moving core of the flow and also gives $F(0) = 1$.

    \item A \emph{flat} profile, $W = 1$, is considered as a limiting case. Unlike the other two profiles, it does not approach the mean-flow profile at low frequencies and gives a steady-state gain of $F(0) = 0.86$.
\end{enumerate}

\subsection{Plug-flow limit: the convective model of Schuller et al.}
\label{sec:plug}

\begin{figure}[!t]
\centering
\includegraphics[width=0.9\columnwidth]{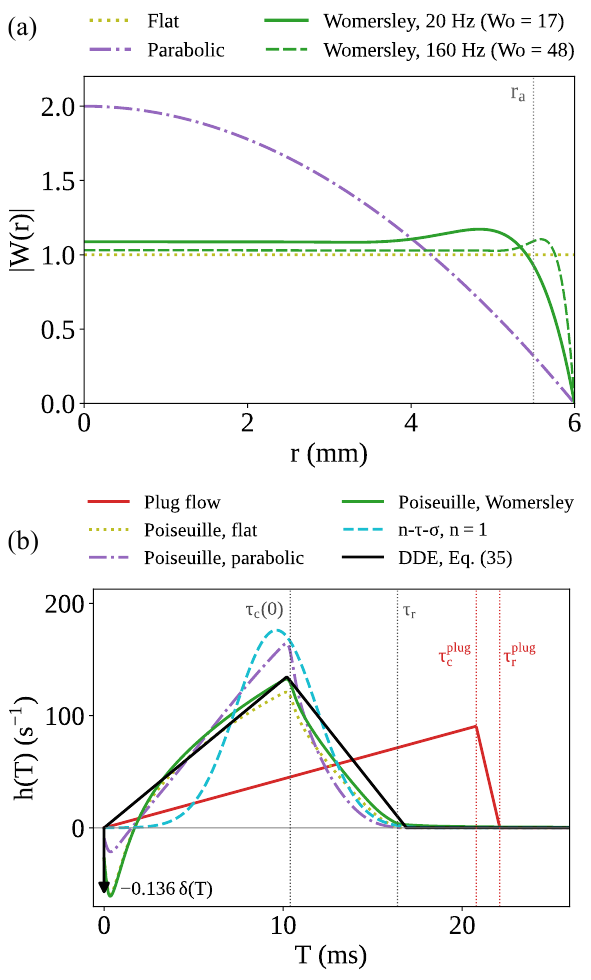}
\caption{\label{fig:kernels}(a) Disturbance profiles $W(r)$ for the flat, parabolic and Womersley cases. (b) Impulse responses of the plug-flow model (Sec.~\ref{sec:plug}), the $n$--$\tau$--$\sigma$ model (Sec.~\ref{sec:validation}), the DDE (Eq.~\ref{eq:ddefit}), and the Poiseuille model with flat, parabolic, and Womersley disturbance profiles.}
\end{figure}

For a uniform mean flow, $u_0 = \bar{u}$, and a uniform disturbance, $W = 1$, the steady flame is a straight cone with half-angle $\varphi(r)=\alpha$, for which $\bar{u}\sin\alpha = S_L$. The wrinkle propagation speed, $v = S_L\cos\alpha$, and the area weight, $w = 2\pi\cos\alpha$, are constants. The two characteristic timescales are then rigidly linked. The wrinkle transit time is $\tau_r = L_f/(\bar{u}\cos\alpha)$, where $L_f$ is the slant length, while the tip arrival time is $\tau_c (0) = \tau_r\cos^2\alpha$. In this case, Eq. (\ref{eq:kernel}) reduces exactly to a triangular impulse response (Supplementary Section~\ref{sec:s_plug}) that rises linearly from $T = 0$ to its peak at $\tau_c(0)$ and then decreases linearly to zero at $\tau_r$ (Fig. \ref{fig:kernels}b). The corresponding transfer function obtained from Eq. (\ref{eq:Fmodel}) is that of Schuller et al.~\cite{Schuller2003},
\begin{equation}
F_{\mathrm{plug}}(\omega) = \frac{2}{X^2(1 - \beta)}\left[1 - e^{-iX} + \frac{e^{-iX\beta} - 1}{\beta}\right],
\label{eq:Fplug}
\end{equation}
where $X = \omega\tau_r$ and $\beta = \cos^2\alpha$. Using the measured $L_f$ and $\alpha$, the characteristic times are $\tau_r = 22.1$ ms and $\tau_c(0) = 20.8$ ms.
In the Poiseuille-flow case, by contrast, the two times are decoupled. The disturbance reaches the flame tip at the centreline velocity, $2\bar{u}$, whereas wrinkles propagate radially across the flame at a speed of $v(r)$.

%% ======================================================================
\section{Measured response and comparison with kinematic models}
\label{sec:ftf}
\begin{figure}[!t]
\centering
\includegraphics[width=0.9\columnwidth]{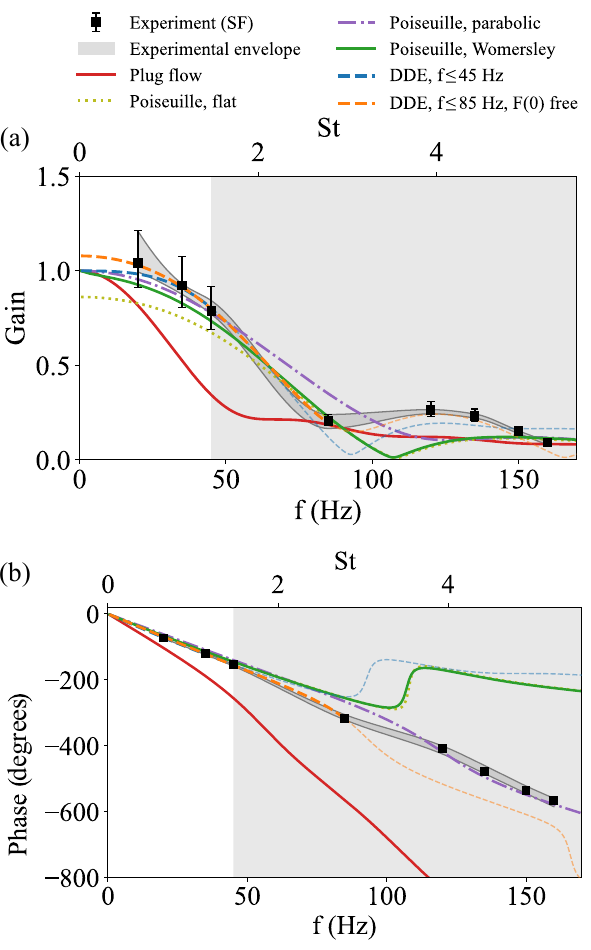}
\caption{\label{fig:ftfmodels}Measured SF gain (mean of three forcing amplitudes, bars correspond to the 95 \% interval) and phase compared with the plug-flow model and the Poiseuille model with three disturbance profiles, and with the DDE fitted to the SF tones up to 45 Hz ($F(0)$ = 1) and up to 85 Hz ($F(0)$ free). Faded plots correspond to DDE outside its fitting band.}
\end{figure}

Figure~\ref{fig:ftfmodels} shows the measured flame response alongside the estimations from the theoretical models (values tabulated in Supplementary section~\ref{sec:s_ftf}). Up to 45~Hz, the gain decreases from 1.04 to 0.79, while the phase decreases approximately linearly. At 20~Hz, the gain exceeds unity, although not significantly, as the 95\% confidence interval spans 0.91-1.21. At 85~Hz, the gain drops to 0.21. It then increases slightly to 0.26 and 0.23 at 120 and 135~Hz, respectively, before decreasing to 0.09 at 160~Hz.

Table~\ref{tab:models} summarises the comparison with the theoretical models. The plug-flow model, with $\tau_c(0) = H_f/\bar{u} = 20.8$~ms and $\tau_r = 22.1$~ms, predicts a roll-off at much lower frequencies than observed and performs poorly across the entire frequency range, with an error of 92\% up to 45~Hz. 
With the Poiseuille mean velocity profile, the predictions obtained using the parabolic and Womersley disturbance profiles lie within the 95\% confidence intervals up to 45~Hz. In contrast, the flat disturbance profile consistently underpredicts the measured gain over the same frequency range.
The phase is reproduced within $6$--$15^\circ$ (by the models that employ the Poiseuille mean velocity profile), with the measured phase lagging slightly behind the predictions. The Womersley profile gives the lowest error in this frequency range (16\%).

\begin{table*}[!t]
\caption{\label{tab:models}Relative error of the kinematic models (no fitted parameters) with respect to the measured FTF.}

\centering
\fontsize{8pt}{9pt}\selectfont
\begin{tabular}{lccccc}
\toprule
Model & $f\le45$ Hz & $f \le 85$ Hz & All $f$ & Gain only, all $f$ & rms phase error, all $f$ \\
\midrule
Plug flow (Schuller) & 92\% & 112\% & 128\% & 41\% & $108^\circ$ \\
Poiseuille, flat $u'$ & 23\% & 58\% & 72\% & 36\% & $56^\circ$ \\
Poiseuille, parabolic $u'$ & 22\% & 70\% & 59\% & 39\% & $22^\circ$ \\
Poiseuille, Womersley $u'$ & 16\% & 56\% & 73\% & 33\% & $58^\circ$ \\
\bottomrule
\end{tabular}
\end{table*}

Above 45~Hz, all models deviate from the measured response. At 85~Hz, all three Poiseuille variants lead the measured phase by 52--63$^\circ$. The Womersley and flat profiles predict a deep gain notch near 107 Hz, where contributions from the flame base and tip cancel, followed by a phase jump. This frequency lies between the forcing frequencies of 85 and 120 Hz, so the present data can neither confirm nor exclude such a notch. Measurements at intermediate frequencies are needed to test this prediction. The parabolic disturbance profile, which does not predict the notch, reproduces the measured phase above 100~Hz, giving the lowest RMS phase error (22$^\circ$). It should be noted that the agreement between a model $F_p$ and the measurements $F_m$ is quantified by the relative complex error,
\begin{equation}
{e = \left[\frac{1}{N}\sum_{i=1}^{N}\left|\frac{F_p(\omega_i)-F_{m,i}}{F_{m,i}}\right|^2\right]^{1/2},
\label{eq:relerr}
}\end{equation}
$e$ is the RMS over the $N$ tones of the complex deviation normalized by the measured value at that tone. 
%However, it overpredicts the gain at 85~Hz (0.35 compared with the measured value of 0.21).

%% ======================================================================
\section{Physics-constrained delay model}
\label{sec:dde}

\subsection{Model form}
Differentiating the convolution (Eq. \ref{eq:conv}) twice gives $\ddot{\qt} = \int h''(T)\,\utl(t - T)\,\dd T$. If $h$ consists of straight segments, $h''$ is a set of spikes at its corners, and the integral collapses to a sum of delayed inputs. The short negative lobe of the Poiseuille kernel can be represented by the term $-a\,\delta(T - \tau_a)$, which becomes a delayed second derivative of the input. The model is therefore a DDE of the form,
\begin{equation}
\ddot{\qt}(t) + a\,\ddot{\utl}(t - \tau_a) = \sum_{j=1}^{3} c_j\,\utl(t - \tau_j),
\label{eq:dde}
\end{equation}
with $F(\omega) = -\omega^{-2}\sum_j c_j e^{-i\omega\tau_j} - a\,e^{-i\omega\tau_a}$ and $h(T) = \sum_j c_j (T - \tau_j)_+ - a\,\delta(T - \tau_a)$. A finite kernel with unit area requires
\begin{equation}
\sum_j c_j = 0, \quad \sum_j c_j\tau_j = 0, \quad \tfrac12\sum_j c_j\tau_j^2 - a = F(0) = 1.
\label{eq:constraints}
\end{equation}
With these constraints, the continuous part of $h(T)$ vanishes for $T > \tau_3$ (Fig. \ref{fig:kernels}b) and forms a triangle with vertices at $\tau_1$, $\tau_2$ and $\tau_3$. Since the area under the curve $h(T)$ is $F(0)$, the triangular portion of $h(T)$ has an area of $(F(0) + a)$.

The kinematic kernel in Fig.~\ref{fig:kernels}(b) starts at $T = 0$. This is a consequence of the flame being anchored at the rim, such that the velocity disturbance leaving the tube acts on the flame base without delay. Therefore, in the analysis below, $\tau_a$ and $\tau_1$ are set to zero. When they are left free, as tabulated in Table~\ref{tab:dde} and Supplementary section~\ref{sec:s_dde}, all fits based on experimental data up to 85~Hz return $\tau_a < 10^{-3}$~ms and $\tau_1 \le 0.34$~ms. Of the eight parameters of Eq.~(\ref{eq:dde}), six then remain: $a$, $c_1$, $c_2$, $c_3$, $\tau_2$ and $\tau_3$. For given delays, the constraints fix three of the four coefficients, leaving one coefficient and the two delays free. The coefficients are obtained by constrained least squares and the delays by multi-start Nelder--Mead minimisation of the error of Eq.~(\ref{eq:relerr}).

\subsection{Identification}
\label{sec:identification}
The SF tones at 20, 35 and 45~Hz, three per frequency, provide six real data, the gain and phase at each frequency, and the run-to-run scatter between the three tones sets the noise level. Fitting the DDE to them gives
\begin{equation}
\begin{split}
\ddot{\qt} + 0.136\,\ddot{\utl}(t) = {}& 13\,183\,\utl(t)\\
&- 33\,337\,\utl(t - 10.21)\\
&+ 20\,154\,\utl(t - 16.89),
\end{split}
\label{eq:ddefit}
\end{equation}
with delays in ms and coefficients in s$^{-2}$, and an error of 5.0\%. 
The delay $\tau_2$ lies close to the kinematic tip-arrival time (Fig.~\ref{fig:kernels}(b), $\tau_c(0) = 10.4$~ms), while $\tau_3$ is close to the wrinkle transit time ($\tau_r = 16.4$~ms). Fixing the delays to their theoretical values raises the error only to 5.6\% (Table~\ref{tab:dde}).

\begin{table*}[!t]
\caption{\label{tab:dde}Identified DDEs (Eq.~\ref{eq:dde}). All delays are fitted except in the second row, where $\tau_2$ and $\tau_3$ are fixed at their kinematic values. $\tau_a$ and $\tau_1$ are fixed at zero in rows 1–3. Errors are reported for the fitted dataset and for predictions on the other dataset without refitting. The run-to-run scatter (noise floor) of the tones in each dataset and band, pooled over the forcing frequencies, is given in brackets.}
\centering
\fontsize{8pt}{9pt}\selectfont
\setlength{\tabcolsep}{3pt}
\begin{tabular}{llcccccc}
\toprule
Fit on & Band & $\tau_1, \tau_2, \tau_3$ (ms) & $a$ & $F(0)$ & Fit error & Predicts & Prediction error \\
\midrule
SF & $f\le45$ Hz & 0, 10.21, 16.89 & 0.136 & 1 & 5.0\% [2.8] & DF & 9.7\% [3.7] \\
SF & $f\le45$ Hz & 0, 10.4, 16.4 (fixed) & 0.134 & 1 & 5.6\% [2.8] & DF & 9.6\% [3.7] \\
DF & $f\le45$ Hz & 0, 13.33, 13.63 & 0.110 & 1 & 9.2\% [3.7] & SF & 5.7\% [2.8] \\
SF & $f\le85$ Hz & 0.14, 13.48, 13.78 & 0.092 & 1 & 9.5\% [8.8] & DF & 10.5\% [5.8] \\
DF & $f\le85$ Hz & 0.03, 13.41, 13.71 & 0.103 & 1 & 9.4\% [5.8] & SF & 10.6\% [8.8] \\
\midrule
\multicolumn{3}{l}{Theory: $\tau_c(0) = H_f/2\ub = 10.4$ ms, $\tau_r = 16.4$ ms} & & & & & \\
\bottomrule
\end{tabular}
\end{table*}

\begin{figure}[!t]
\centering
\includegraphics[width=0.87\columnwidth]{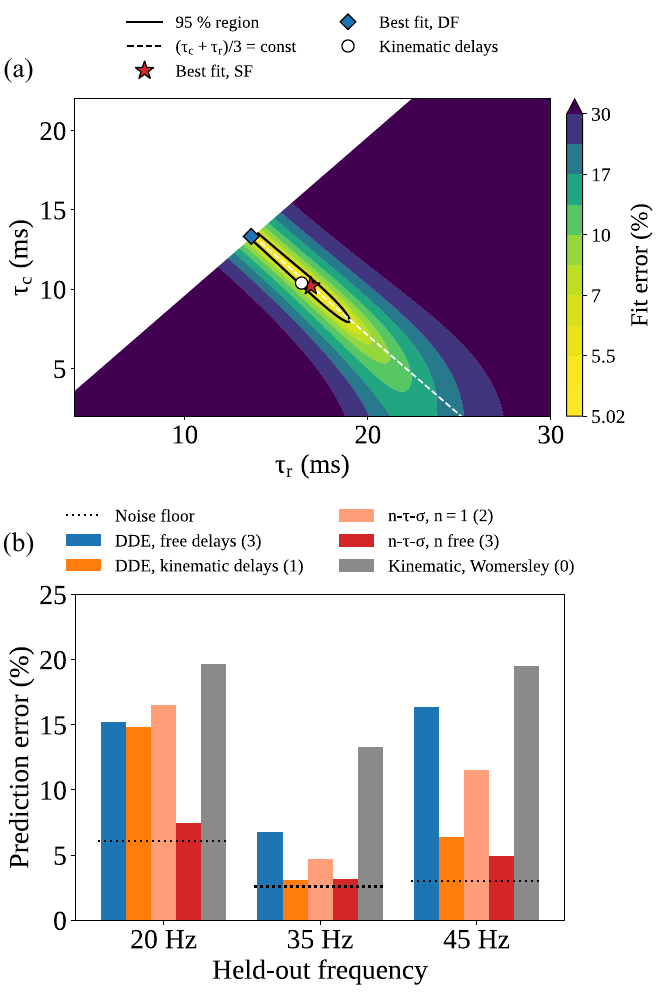}
\caption{\label{fig:ident}(a) Fit error over $(\tau_c, \tau_r)$, with coefficients refitted at each point. The solid line indicates the 95\% confidence region (F-test), and the dashed line indicates the constant-centroid contour $(\tau_c + \tau_r)/3$ passing through the optimum. (b) Error in predicting all 31 tones at a held-out frequency using fits to the SF tones at the other two frequencies, for the DDE, the $n$--$\tau$--$\sigma$ model (Eq.~\ref{eq:ntausigma}), and the kinematic Womersley model. The number of fitted parameters is given in brackets, and the dotted lines indicate the noise floor of the 31 tones.}
\end{figure}

Figure~\ref{fig:ident}(a) shows the fit error over $(\tau_c, \tau_r)$, with the coefficients refitted at each point. The 95\% confidence region, from the F-test for nonlinear least squares~\cite{Bates1988}, is a narrow valley in which $\tau_c(0)$ spans 8.0--13.5~ms and $\tau_r$ spans 13.6--19.0~ms, while the centroid of the triangular part of $h(T)$ along the $T$ axis (Fig.~\ref{fig:kernels}b), $\bar\tau = (0 + \tau_c + \tau_r)/3$, varies only between 8.9 and 9.2~ms. The valley arises because three low forcing frequencies constrain only low-order properties of the kernel. At low frequencies, the phase of the FTF is governed by the mean delay of the kernel, and the gain by its spread (the width of $h(T)$ about its mean delay). Across the valley, the slope of the model phase between 20 and 45~Hz stays within 0.5~ms of $\bar\tau$, as does the measured slope of $3.26^\circ$ per Hz (9.05~ms) from the experimental data. Along the valley, the coefficient $a$ and the spread of the triangle also change together, so that the gain is preserved. Kernels in the valley therefore give nearly the same FTF at the forcing frequencies, and the minimum is not robust. Fitting the DF tones, which lie at the same frequencies, moves the minimum to $\tau_c = 13.3$~ms and $\tau_r = 13.6$~ms at the same $\bar\tau$ (Table~\ref{tab:dde}). The data fix $\bar\tau$ to within $\pm 0.15$~ms, but $\tau_c$ and $\tau_r$ only to about $\pm 3$~ms. The kinematic delays lie inside this confidence region. The data are therefore consistent with them but cannot determine them independently.

The fitted $a = 0.136$ is 2--7 times the area of the negative lobe of the Poiseuille kernels (0.020--0.060). It also compensates for the difference between the triangular and the smooth kinematic kernel, and is therefore not a measure of the base contribution alone (Supplementary material, Sec.~S6).

Up to 85~Hz, the fit errors (9.4--9.5\%) remain close to the run-to-run scatter (5.8--8.8\%). Including 120--160~Hz raises the error to 36\%, and the model form fails. This is expected as the model form is derived from the kinematic formulation of Sec.~\ref{sec:model}, and the measured FTF departs from the kinematic predictions above 45~Hz (Sec.~\ref{sec:ftf}). Above 45~Hz, the fitted model is therefore best regarded as an empirical surrogate.

It is worth noting that the constraints in Eq.~(\ref{eq:constraints}) are essential for identifying the DDE. Unconstrained sparse regression~\cite{Brunton2016} over a library of delayed inputs reproduces the SF data only through non-physical combinations of adjacent delays with large, oppositely signed coefficients (Supplementary Material, Sec.~\ref{sec:s_sparse}). In contrast, imposing the constraints and restricting the model to three delays, an exhaustive search over the same library identifies delays of 0, 10, and 17~ms, which are close to those obtained for the DDE in Eq.~(\ref{eq:ddefit}).

\subsection{Validation}
\label{sec:validation}
Fitted to the SF tones up to 45~Hz, the DDE predicts the DF tones to 9.7\%, and the model fitted to the DF tones predicts the SF tones to 5.7\% (Table~\ref{tab:dde}). Up to 85~Hz, the cross-prediction errors are 10.5 and 10.6\%, close to the 5.8--8.8\% run-to-run scatter. Since the SF and DF responses coincide at each frequency (Sec.~\ref{sec:linearity}), this mainly confirms linearity. Two stronger tests are therefore performed: the prediction of a held-out forcing frequency, compared with a standard baseline model, and the prediction of the measured time series.

The baseline is the Gaussian distributed-time-delay ($n$--$\tau$--$\sigma$) model~\cite{Polifke2020}, with a similar number of parameters. Its impulse response distributes the delays normally about a mean delay ${\tau_g}$ with standard deviation $\sigma_g$,
\begin{equation}
\begin{gathered}
h(T) = \frac{n}{\sigma\sqrt{2\pi}}\,\exp\!\left[-\frac{(T-\tau_g)^2}{2\sigma_g^2}\right], F(\omega) = n\,e^{-i\omega\tau_g - \omega^2\sigma_g^2/2}
\end{gathered}
\label{eq:ntausigma}
\end{equation}
where $n = F(0)$ is the steady-state gain. The phase, $-\omega\bar\tau$, is proportional to frequency, and the gain decays at a rate set by $\sigma$. The model is fitted to the same SF tones with the same error (Eq.~\ref{eq:relerr}), in two forms. One with $n = 1$ (steady-state gain fixed at unity, as in the DDE) has two free parameters ($\tau_g = 9.6$~ms, $\sigma_g = 2.3$~ms); and the second, with a free $n$, has three parameters ($\tau_g = 9.6$~ms, $\sigma_g = 2.9$~ms, $n = 1.12$).

In the first test, each model is fitted to the SF tones at two frequencies and predicts all 31 tones (3 SF, 28 DF) at the third (Fig.~\ref{fig:ident}b). With the delays fixed at their kinematic values, only one parameter remains to be fitted. The resulting DDE predicts the response at 35~Hz with an error of 3.1\%, close to the run-to-run scatter of the 31 tones at this frequency (noise floor of 2.6\%), and at 45~Hz with an error of 6.4\%.
With free delays, the two training frequencies provide insufficient information to constrain the delays reliably. Consequently, the prediction error increases to 7\% at 35~Hz and 16\% at 45~Hz. \textcolor{black}{At 20~Hz, both DDEs give prediction errors of approximately 15\% for all 31 tones, compared with 7.8\% for the kinematic delays and 8.8\% for the free delays when evaluated using the three SF tones alone.} The kinematic Womersley model, with no fitted parameter, gives 13--20\% at all three frequencies. A fitted coefficient is therefore needed, but with the kinematic delays one suffices.

The $n$--$\tau$--$\sigma$ model with $n = 1$ is less accurate than the one-parameter DDE at all three frequencies (16.5, 4.7 and 11.5\%). With $n$ free, it gives the lowest errors (7.5, 3.2 and 4.9\%). At 20~Hz in particular, the free gain absorbs the higher DF gain. This advantage comes from relaxing $F(0) = 1$. The fitted $n = 1.12$ lies within the transducer-sensitivity uncertainty of the gain ($-12$/$+17$\%, Sec.~\ref{sec:ftfest}), so the data cannot decide whether the steady-state gain differs from unity. None of the models extrapolates to 85~Hz (errors of 80--158\% for the DDE and $n$--$\tau$--$\sigma$ models). Fit quality alone therefore does not single out the DDE. Among the models that satisfy $F(0) = 1$, however, the DDE with the kinematic delays gives the lowest hold-out errors with the fewest fitted parameters, and its delays have a physical origin.

\begin{figure}[!t]
\centering
\includegraphics[width=0.87\columnwidth]{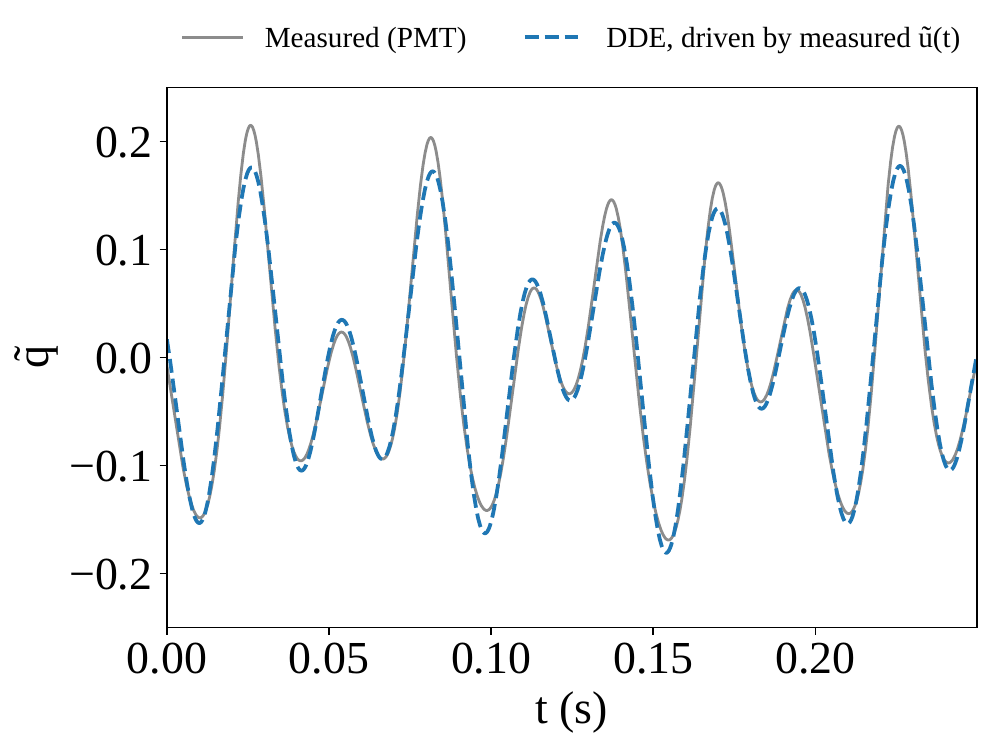}
\caption{\label{fig:timeseries}Measured PMT signal of a DF run ($f_1 = 20$~Hz, $f_2 = 35$~Hz) and the prediction of the DDE of Eq.~(\ref{eq:ddefit}), driven by the measured velocity without refitting.}
\end{figure}

In the second test, the DDE is used in the time domain. For the 14 DF runs with both tones at or below 45~Hz, the measured velocity $\utl(t)$ is used as input to Eq.~(\ref{eq:ddefit}), without refitting, and the predicted heat-release rate is compared with the PMT signal. Figure~\ref{fig:timeseries} shows one run. The DDE follows the beating of the two tones in phase. Its maxima are about 18\% lower than measured, whereas its minima agree to within 5\%. The asymmetry of the measured signal comes from harmonics and combination tones, which a linear model cannot reproduce. Over the 14 runs, the normalized rms error is 20.6\%, close to the 17.3\% of the PMT signal that lies outside the forcing tones (harmonics, sum and difference tones, flicker and noise) and that no linear model can reproduce.

%% ======================================================================
\section{Departure from kinematic theory at higher Strouhal number}
\label{sec:discussion}

Departures of conical-flame transfer functions from kinematic models at higher frequencies are well documented. The first-order model fails as the frequency increases~\cite{Schuller2002}, the phase saturates when the flame base moves~\cite{Kornilov2007,Cuquel2013,Giannotta2024}, gain discrepancies grow with frequency when kinematic models are compared with high-fidelity simulations \cite{Kornilov2009,Steinbacher2019}, and analytical models need additional dispersion or frequency-dependent convection parameters to match the data ~\cite{Steinbacher2019,Jiang2024}. In the present data, for $\mathrm{St} \gtrsim 2.8$, the measured response departs from the kinematic predictions. All Poiseuille variants lead the measured phase by 52-$63^{\circ}$ at 85 Hz, and the measured gain at 120–135 Hz is about twice the predicted value. Whether the gain notch predicted near 107 Hz is present cannot be decided from the present forcing frequencies.

\textit{Probable mechanisms.} Several effects outside the present model act at these frequencies and are consistent with the observations.
\begin{enumerate}
\item \textit{Flame-base dynamics.} The base is lifted and anchored by heat loss to the rim; its oscillation alters the response at high frequency, producing phase saturation and gain changes~\cite{Kornilov2007,Karimi2009,Cuquel2013,Giannotta2024}. The model treats the base as fixed to the rim. However, the experimental images show that the flame base is lifted approximately 0.25-0.5 mm.
\item \textit{Velocity field ahead of the flame.} The disturbance reaching the front is not the tube-exit disturbance convected. Convective velocity perturbations, radial velocity, and flame--flow feedback modify its amplitude and phase~\cite{Schuller2002,Birbaud2006,Steinbacher2022}. 
\item \textit{Stretch.} Curvature and strain damp short wrinkles and modulate the consumption speed. These effects grow with increasing forcing frequency~\cite{Wang2009stretch,Tian2023stretch,Giannotta2024}.
\end{enumerate}

%% ======================================================================
\section{Conclusions}
\label{sec:conclusions}

\begin{enumerate}
\item Up to $\mathrm{St} \approx 1.5$ the FTF of a laminar conical flame on a long tube agrees, without fitted parameters, with a linearised $G$-equation model built on the fully developed exit flow (16\% error for the Womersley disturbance profile, gains within the 95\% bands, phase within $15^\circ$). The plug-flow convective model fails at all frequencies.
\item The Poiseuille kinematics give an impulse response with two geometric delays, the tip arrival time, $\tau_c(0) = H_f/(2\ub) = 10.4$~ms, and the wrinkle transit time, $\tau_r = 16.4$~ms, and a negative contribution from the flat base.
\item A DDE based on the theoretical structure and the constraints of a finite, unit steady-state gain, fitted to SF data up to 45~Hz, predicts the DF responses within 10\% without refitting. The data determine the centroid of its triangular impulse function, $(\tau_c + \tau_r)/3 = 9.0$~ms (kinematic delays: 8.9~ms), which sets the phase slope across the forcing band, but not the two delays separately. With both delays fixed at their kinematic values, the one-parameter model predicts the response at held-out frequencies more accurately than the DDE with free delays or the purely kinematic model. Up to 85~Hz, the DDE model therefore serves as an empirical surrogate while retaining similar predictive capability across the two forcing conditions.
\item For $\mathrm{St} \gtrsim 2.8$, the response departs from all kinematic variants tested, consistent with earlier observations on conical flames. Flame-base dynamics, flow modification ahead of the flame, and flame stretch are the probable causes.
\end{enumerate}

\section*{CRediT authorship contribution statement}
Akhil Aravind: Conceptualization, Methodology, Investigation, Formal analysis, Software, Writing - original draft, Writing - review \& editing; Saptarshi Basu: Conceptualization, Methodology, Supervision, Funding acquisition, Writing - review \& editing.

\section*{Declaration of generative AI and AI-assisted technologies in the manuscript preparation process}
The authors generated some of the data-processing code using Claude Opus (Anthropic 2026), verified it, and take full responsibility for the final content.

\section*{Declaration of competing interest}
The authors declare no known competing financial interests or personal relationships that could have influenced the work reported in this paper.

\section*{Acknowledgments}
A. A. acknowledges funding from the Prime Minister’s Research Fellowship (PMRF). S. B. acknowledges funding from the Indian National Academy of Engineering (INAE) and the J.C. Bose Fellowship.

\FloatBarrier
\bibliographystyle{cnf-num}
\bibliography{dfe-refs}

%% ======================================================================
%% SUPPLEMENTARY MATERIAL
%% ======================================================================
\clearpage
\startsupplement
\twocolumn[{%
\begin{center}
{\Large Supplementary material}\\[4pt]
{\large\bfseries Impulse response of a laminar conical flame with fully developed inflow}\\[4pt]
Akhil Aravind, Saptarshi Basu$^{*}$\\[2pt]
{\small $^{*}$ Corresponding author. E-mail: sbasu@iisc.ac.in}
\end{center}
\vspace{6mm}
}]

\noindent Equation, figure, table and section numbers without the prefix S refer to the main text.

%% ------------------------------------------------------------------------------------------------
\section{FTF from the flame surface area}
\label{sec:s_area}
The flame surface area $A(t)$ obtained from the CH$^*$ images (Sec.~\ref{sec:processing}) provides a second heat-release-rate marker. The phasor of $A'/\bar A$ at each forcing frequency is obtained with the same least-squares fit as for the PMT and the velocity phasor.

\begin{figure*}[!t]
\centering
\includegraphics[width=0.9\textwidth]{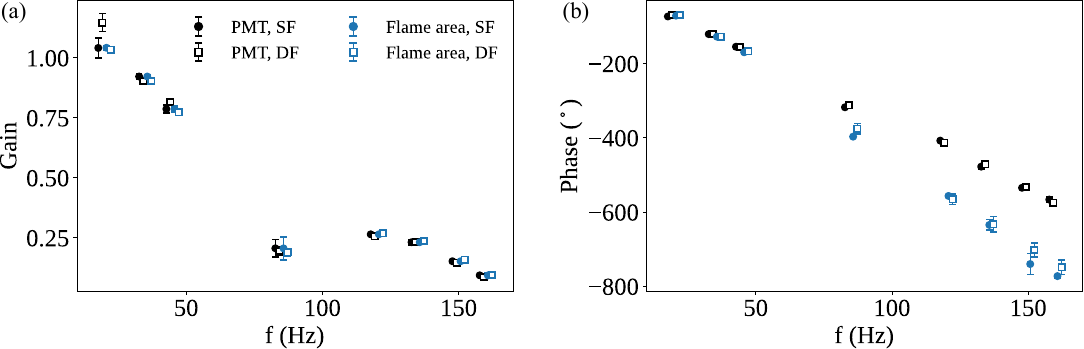}
\caption{\label{fig:s_area}(a) Gain and (b) phase of the FTF from the PMT signal and from the flame surface area $A'/\bar A$, for the SF tones (filled circles, 3 per frequency) and the DF tones (open squares, 28 per frequency). Symbols indicate the means, and error bars indicate the standard deviations across the tones. Symbols are offset in frequency for clarity.}
\end{figure*}

At 35--160~Hz, the mean DF gains of the two markers differ by less than 11\%. At 20~Hz, the flame-area gain is the same under SF and DF forcing (1.04 and 1.03), whereas the PMT gain is 10\% higher under DF forcing (Sec.~\ref{sec:linearity}). The 20~Hz offset therefore arises in the chemiluminescence signal, not in the flame area or the velocity.
Up to 45~Hz, the flame-area phase lags the PMT phase by 2--15$^\circ$ (Fig.~\ref{fig:s_area}b). Above 45~Hz, the lag increases to about 80$^\circ$ at 85~Hz and to 150--210$^\circ$ at 120--160~Hz. 

The agreement between the two markers up to 45~Hz supports the use of the PMT signal for the present model identification, which is based on data in this frequency range. The divergence at higher frequencies is therefore not expected to affect the identified model.

%% ------------------------------------------------------------------------------------------------
\section{Measured flame transfer function}
\label{sec:s_ftf}
Table~\ref{tab:s_ftf} lists the gain and phase of the measured FTF (Fig.~\ref{fig:Measured_Gain_Phase}) for the SF runs, with the 95\% gain interval from the transducer sensitivity (Sec.~\ref{sec:ftfest}).

\begin{table}[!t]
\caption{\label{tab:s_ftf}Measured FTF (SF runs, mean of three amplitudes) with 95\% gain bands from the velocity uncertainty.}
\centering
\small
\begin{tabular*}{\columnwidth}{@{\extracolsep{\fill}}cccc}
\toprule
$f$ (Hz) & St & Gain [95\% band] & Phase \\
\midrule
20 & 0.66 & 1.04 [0.91, 1.21] & $-73^\circ$ \\
35 & 1.15 & 0.92 [0.81, 1.07] & $-121^\circ$ \\
45 & 1.48 & 0.79 [0.69, 0.92] & $-155^\circ$ \\
85 & 2.79 & 0.21 [0.18, 0.24] & $-318^\circ$ \\
120 & 3.93 & 0.26 [0.23, 0.31] & $-408^\circ$ \\
135 & 4.43 & 0.23 [0.20, 0.27] & $-478^\circ$ \\
150 & 4.92 & 0.15 [0.13, 0.18] & $-535^\circ$ \\
160 & 5.25 & 0.09 [0.08, 0.11] & $-566^\circ$ \\
\bottomrule
\end{tabular*}
\end{table}

%% ------------------------------------------------------------------------------------------------
\section{Amplitude dependence of the measured gain and phase}
\label{sec:s_amplitude}
\begin{figure*}[!t]
\centering
\includegraphics[width=0.9\textwidth]{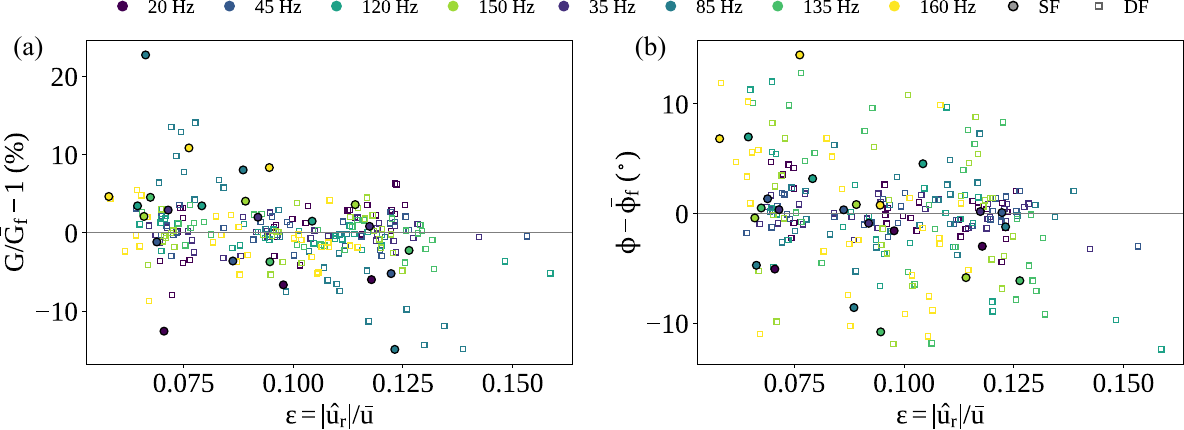}
\caption{\label{fig:s_amplitude}(a) Gain relative to its mean at each forcing frequency and (b) phase deviation from its mean for all 31 tones per frequency (3 SF, circles; 28 DF, squares) against the forcing amplitude $\varepsilon = |\hat{u}_r|/\bar{u}$ of that tone.}
\end{figure*}

Figure~\ref{fig:s_amplitude} shows the variation of gain and phase with forcing amplitude at all excitation frequencies. Apart from 85~Hz, the flame response depends only weakly on the forcing amplitude. Linear fits to the 31 tones at each frequency show that, up to 45~Hz, the gain changes by $-0.1$ to $+1.1\%$ and the phase by less than $0.5^\circ$ per $0.01$ increase in $\varepsilon$. At 85~Hz the gain decreases by about $4.3\%$ per $0.01$ increase in $\varepsilon$, while the phase is essentially unaffected. At 120-160~Hz, the gain changes by less than $0.7\%$ and the phase by at most about $1.9^\circ$ per $0.01$ increase in $\varepsilon$. Within the investigated range, the flame response is therefore close to linear. For the DF cases (224 tones), the gain lies within $0.85$--$1.17$ of the SF gain at the same frequency and amplitude (mean absolute deviation $4.6\%$ from unity), and the phase differs by at most $22^\circ$ (mean absolute difference $4.7^\circ$).

%% ------------------------------------------------------------------------------------------------
\section{Harmonic content of the heat-release response}
\label{sec:s_harmonics}
\begin{figure}[!t]
\centering
\includegraphics[width=\columnwidth]{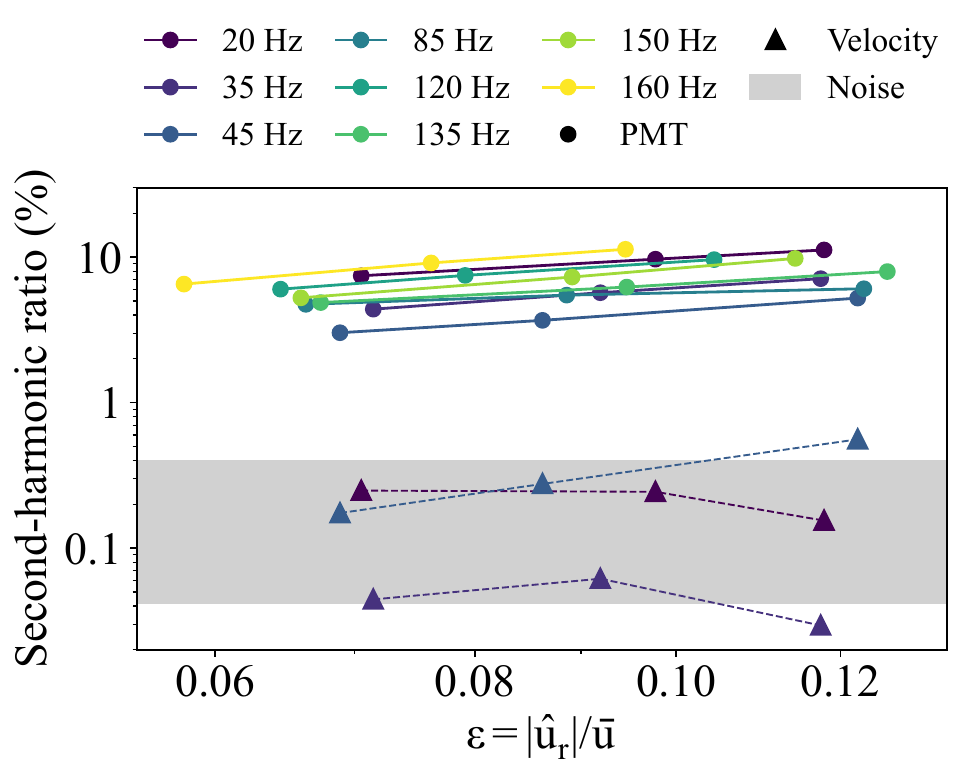}
\caption{\label{fig:s_harmonics}Ratio of the second-harmonic to first-harmonic amplitude as a function of forcing amplitude $\varepsilon$ for the SF runs. The heat-release signal from the PMT is represented with filled circles, and the acoustic velocity is marked by triangles (20--45~Hz). The grey band indicates the spectral noise level in the frequency bins neighbouring $2f$.}
\end{figure}
In every SF run, the heat-release signal contains a second harmonic well above the noise level. The ratio $|\hat{q}(2f)|/|\hat{q}(f)|$ ranges from 3.6 to 9.7\% (median across the three amplitudes at each frequency), compared with a spectral noise level of 0.04--0.4\% in the neighbouring frequency bins around $2f$. The third harmonic is at most 2.5\%. The velocity signal contains less than 0.6\% at $2f$, indicating that the second harmonic is generated predominantly by the flame rather than imposed by the loudspeaker.

The second-harmonic ratio increases in proportion to the normalised velocity amplitude, $\varepsilon = |\hat{u}_r|/\bar{u}$, indicating that the flame response is weakly nonlinear (Fig.~\ref{fig:s_harmonics}). In a weakly nonlinear system, the first-harmonic amplitude grows as $\varepsilon$ and the second-harmonic amplitude as $\varepsilon^2$, so their ratio scales with $\varepsilon$. The first nonlinear correction to the first harmonic is of order $\varepsilon^3$, so the gain $|\hat{q}(f)|/\varepsilon$ departs from its linear value only at order $\varepsilon^2$. The presence of higher harmonics does not, by itself, invalidate a linear FTF; its applicability is examined in Sec.~\ref{sec:linearity} by comparing the gain and phase at each forcing frequency under single- and dual-frequency forcing.

%% ------------------------------------------------------------------------------------------------
\section{Plug-flow limit of the kernel}
\label{sec:s_plug}
This section shows that, for a plug flow, the kernel of Eq.~(\ref{eq:kernel}) reduces to the triangular impulse response of Sec.~\ref{sec:plug}.
With $u_0 = \ub$ the front is a straight cone with $\ub\sin\alpha = S_L$. Then $v = S_L\cos\alpha$, $\sigma = (R - r)/v$, $\tau_c(\sigma_1) = \sigma_1\cos^2\alpha$, $W = 1$ and $\Omega = 2\pi S_L\cos^2\alpha$, and the total delay is $D = \sigma - \sigma_1\sin^2\alpha$. Evaluating Eq.~(\ref{eq:kernel}),
\begin{equation}
h(T) = \frac{2\pi\ub S_L\cos^2\alpha}{\bar A\sin^2\alpha}\min\!\left(T\tan^2\alpha,\ \tau_r - T\right)
\end{equation}
for $0 \le T \le \tau_r$, with $\bar A = \pi R^2/\sin\alpha$: a triangle peaking at $\tau_c(0) = \tau_r\cos^2\alpha = H_f/\ub$ with unit area, the kernel of~\cite{Schuller2003, Blumenthal2013, Steinbacher2019}. Its second derivative gives $\ddot{\qt} = s_1\utl(t) + (s_2 - s_1)\utl(t - \tau_c(0)) - s_2\utl(t - \tau_r)$ with $s_1 = 2/(\tau_r\tau_c(0))$ and $s_2 = 2/[\tau_r(\tau_c(0) - \tau_r)]$.

\begin{figure*}[!t]
\centering
\includegraphics[width=0.9\textwidth]{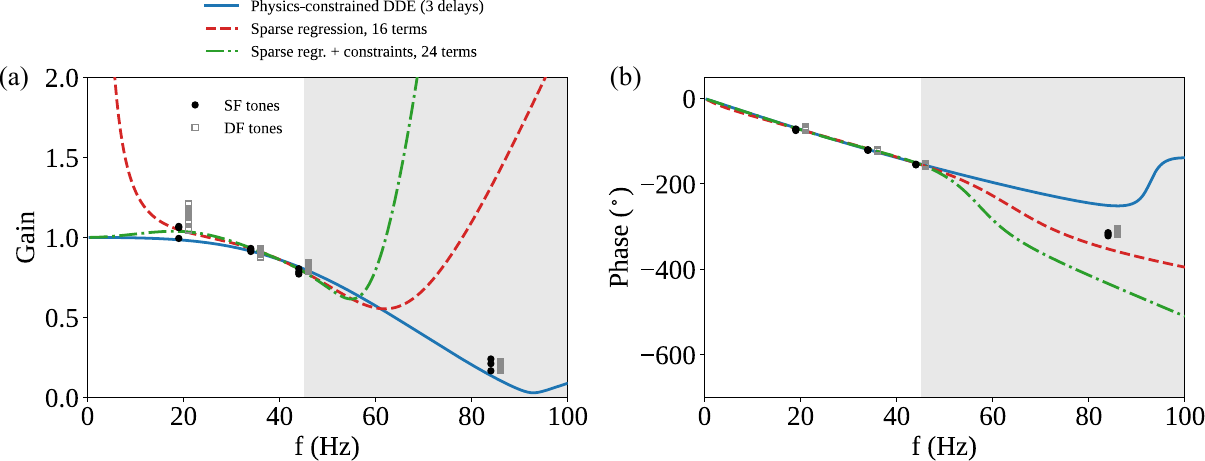}
\caption{\label{fig:s_sparse}Comparison of the physics-constrained DDE (three delays) with sparse-regression models identified using a library of 58 delayed inputs, all fitted to the same SF tones ($f \le 45$~Hz). The shaded region indicates frequencies above 45~Hz. (a) Gain and (b) phase.}
\end{figure*}

%% ------------------------------------------------------------------------------------------------
\section{Additional details of the DDE identification and validation}
\label{sec:s_dde}
This section collects details of the identification and validation of the DDE (Sec.~\ref{sec:dde}).

\subsection{Kernel moments and the confidence valley}
For small $\omega$,
\begin{equation}
F(\omega) = F(0)\exp\left(-i\omega M_1 - \omega^2\sigma_h^2/2 + \dots\right),
\end{equation}
where $M_1$ and $\sigma_h^2$ are the mean and variance of the normalised kernel $h/F(0)$. Thus, the low-frequency phase is governed by the mean delay of the kernel, while the leading-order gain variation is governed by its spread. The mean delay of the full kernel, $(1 + a)\bar\tau \approx 10.3$~ms, is larger than $\bar\tau$ because of the spike contribution and governs the phase only as $\omega \to 0$. 
Along the valley of Fig.~\ref{fig:ident}(a), the spread of the triangle (3.2--3.9~ms) and $a$ (0.10--0.19) change together, approximately preserving the kernel variance and hence the low-frequency gain. Once the mean delay and variance are matched, the remaining differences between kernels, mainly the asymmetry of the triangle, enter the frequency response at third order in $\omega$. The SF and DF best fits, and the kinematic delays differ by less than 2\% in gain and $2^\circ$ in phase between 20 and 45~Hz, although their gains at 85~Hz range from 0.12 to 0.20. The kinematic delays lie within 0.5~ms of the SF optimum.

\subsection{Interpretation of the coefficient $a$}
Since $F(0) = 1$ and $a > 0$, the triangle has an area $1 + a$ larger than unity, and the spike $-a\,\delta(T)$ represents an instantaneous response of $\qt$ to $\utl$. The value of $a$ is set mainly by the fit to the gain. Fitted to the FTFs of the parabolic and Womersley kinematic models, the DDE also gives values of $a$ above their expected lobe areas (0.051 and 0.075, against 0.020 and 0.060). The coefficient $a$ therefore also compensates for the difference between the triangular and the smooth kinematic kernel, and is not a measure of the base contribution alone.

\subsection{Fits beyond 45 Hz}
Table~\ref{tab:s_ddefits} lists the two DDE fits not shown in Table~\ref{tab:dde}. With $F(0)$ left free, the fit up to 85~Hz gives delays of 11.9 and 15.4~ms and $F(0) = 1.08$, with an error of 9.0\%. Including 120--160~Hz raises the error to 36\%, and $a$ becomes negative ($-0.108$, with $\tau_a = 1.88$~ms). Since $F \to -a\,e^{-i\omega\tau_a}$ as $\omega \to \infty$, $a$ is then set by the high-frequency response, and the model form fails above 85~Hz.

\subsection{Details of the $n$--$\tau$--$\sigma$ baseline}
A physical (causal) kernel must vanish for $T < 0$. The Gaussian does not, but for the fitted values less than 0.1\% of its area lies at $T < 0$, which is negligible. The model is fitted by multi-start nonlinear least squares. With $n = 1$, the errors are 7.2\% (SF fit) and 10.1\% (DF prediction), against 5.6\% and 9.6\% for the DDE with the kinematic delays. With $n$ free, the errors drop to 5.0\% and 6.5\%, but $F(0) = 1$ is no longer satisfied.

%% ------------------------------------------------------------------------------------------------
\begin{table*}[!t]
\caption{\label{tab:s_ddefits}Additional DDE fits (Eq.~\ref{eq:dde}). All delays are fitted. Errors are reported for the fitted dataset and for predictions on the other dataset without refitting. Run-to-run scatter (noise floor) is given in brackets.}
\centering
\small
\setlength{\tabcolsep}{3pt}
\begin{tabular}{llccccccc}
\toprule
Fit on & Band & $\tau_a$ (ms) & $\tau_1, \tau_2, \tau_3$ (ms) & $a$ & $F(0)$ & Fit error & Predicts & Prediction error \\
\midrule
SF & $f\le85$ Hz & $<10^{-3}$ & 0.34, 11.92, 15.43 & 0.064 & 1.08 (free) & 9.0\% [8.8] & DF & 9.1\% [5.8] \\
SF & all $f$ & 1.88 & 1.49, 10.80, 13.47 & $-0.108$ & 1 & 36.3\% [8.1] & DF & 35.4\% [8.8] \\
\bottomrule
\end{tabular}
\end{table*}

\section{Unconstrained sparse regression}
\label{sec:s_sparse}

To examine whether the structure imposed in Eq.~(\ref{eq:dde}) is necessary, the same input--output form,
\begin{equation}
    \ddot{\qt} + a\,\ddot{\utl} = \sum_k c_k\,\utl(t-\tau_k),
\end{equation}
is identified using sequentially thresholded least squares (STLSQ)~\cite{Brunton2016} over a library of 58 delayed inputs, with $\tau_k$ ranging from 0 to 28.5~ms in steps of 0.5~ms, together with the $\ddot{\utl}$ term. Since the library is linear in the input, the time-domain regression can equivalently be expressed in terms of the frequency response, $F(\omega) = -\omega^{-2}\sum_k c_k e^{-i\omega\tau_k} - a$, at the forcing frequencies. The nine SF tones up to 45~Hz are therefore used to evaluate the models, with the relative complex error defined in Eq.~(\ref{eq:relerr}). The threshold is varied to obtain models with different numbers of active terms.
Models with 11--59 active terms reproduce the SF data with an error close to the run-to-run noise floor (2.8\% for the nine SF tones, against 5.0\% for the DDE) and predict the DF data with errors of 7.6--7.8\% (compared with 9.7\% for the DDE). As the number of active terms is reduced further, the error increases to 17\% for a three-term model. 

However, the good-fitting models are neither unique nor physically interpretable (Fig.~\ref{fig:s_sparse}). Their delays occur in adjacent pairs with large, oppositely signed coefficients, reaching $8\times10^5$~s$^{-2}$ for the 16-term model. Since the coefficients do not sum to zero, the resulting kernel does not return to zero, causing the predicted gain to increase as $\omega^{-2}$ below 20~Hz ($|F| = 35$ at 1~Hz). Above 45~Hz, the gain also increases, reaching 1.4 at 85~Hz, compared with the measured value of 0.21.

The three-delay structure provides a more discriminating test. An exhaustive search over all 30\,856 delay triples in the library, subject to the constraints of Eq.~(\ref{eq:constraints}), identifies delays of 0, 10 and 17~ms, with an error of 5.1\%. These are the delays of the DDE in Eq.~(\ref{eq:ddefit}), to within the 0.5-ms grid resolution. Thus, although the delayed-input library contains the DDE, unconstrained sparse regression does not recover its compact structure. The three-delay constraint is necessary to obtain a physically interpretable and identifiable model.

\FloatBarrier

\end{document}